\documentclass[preprint,superscriptaddress,a4paper,showpacs,showkeys,11pt,nofootinbib, floatfix]{revtex4}
\usepackage{graphicx} % Required for inserting images
\usepackage{amsmath}% Required for inserting images
\usepackage{booktabs}
\usepackage{siunitx}
\usepackage{url}
\usepackage{xcolor}
\usepackage[colorlinks,
            bookmarksnumbered=true,
            bookmarks=true,
            hyperfootnotes=true,
            ]
           {hyperref}
  \hypersetup{
    linktocpage = true,
    linkcolor = blue,
    urlcolor = blue,
    colorlinks = true,
    linkcolor = teal,
    anchorcolor = blue,
    citecolor = teal,
    urlcolor = teal
}

\def\pom{{I\!\!P}}

\begin{document}
\title{Diffractive production of Mueller–Navelet jets at the Large Hadron Collider}

\author{Jo\~ao V. {\sc Bulh\~oes}}
\email{joaovitor1729@gmail.com}
\affiliation{Institute of Physics and Mathematics, Federal University of Pelotas (UFPel), \\
  Postal Code 354,  96010-900, Pelotas, RS, Brazil}
  \affiliation{Universidad
de Alcalá (UAH), Departamento de Física y Matemáticas, Campus Universitario, Alcalá de Henares, E-28805, Madrid, Spain}

\author{Francesco G. {\sc Celiberto}}
\email{francesco.celiberto@uah.es}
\affiliation{Universidad
de Alcalá (UAH), Departamento de Física y Matemáticas, Campus Universitario, Alcalá de Henares, E-28805, Madrid, Spain}

\author{Victor P. {\sc Gon\c{c}alves}}
\email{barros@ufpel.edu.br}
\affiliation{Institute of Physics and Mathematics, Federal University of Pelotas (UFPel), \\
  Postal Code 354,  96010-900, Pelotas, RS, Brazil}

\begin{abstract}
{
We propose a study of Mueller--Navelet jet production in single- and double-diffractive proton--proton collisions at $\sqrt{s}=14~\mathrm{TeV}$, focusing on higher-order corrections, scale dependence, and prospects for precision tests of high-energy QCD. The associated cross sections are estimated in a resolved-Pomeron framework, combining diffractive parton distribution functions with next-to-leading-logarithmic BFKL evolution and next-to-leading-order jet impact factors. We present rapidity and transverse-momentum spectra, azimuthal moments, and moment ratios for symmetric and disjoint jet transverse-momentum intervals, comparing natural scales with Brodsky--Lepage--Mackenzie optimized choices. Our predictions show sizeable higher-order corrections to azimuthally averaged rates and reduced azimuthal correlations as the rapidity separation increases. The pronounced scale sensitivity motivates an observable-by-observable assessment of perturbative stability. Although the absolute normalization depends on diffractive PDFs and soft gap-survival effects, the normalized angular observables are expected to depend only mildly on them. These results provide benchmarks for quantitative tests with proton-tagged jets and highlight the need for realistic proton acceptance, propagation of diffractive-PDF uncertainties, and validation of angular reconstruction for precision phenomenology.
}
\end{abstract}

\keywords{
{
Mueller--Navelet jets; Hard diffraction; High-energy resummation; Diffractive parton distributions; Perturbative QCD
}
}

\maketitle
%\documentclass[prd,aps,preprint,tightenlines,showpacs,nofootinbib,superscriptaddress]{revtex4-1}

%\usepackage{graphicx}
%\usepackage{subcaption}
%\usepackage{caption}
%\usepackage{amsmath}
%\usepackage{amssymb}
%\usepackage{ragged2e}

%\begin{document}

%\title{Diffractive MN Jets}

%\maketitle

\setcounter{tocdepth}{3}
\begingroup
\renewcommand{\tocname}{{\Large\bfseries Contents}}
\renewcommand{\baselinestretch}{1.00}\normalsize
\setlength{\parskip}{3pt}
\tableofcontents
\endgroup

%==========================
\section{Introduction}
\label{sec:intro}
%==========================

{Precision studies of strong interactions at the Large Hadron Collider (LHC), and at future hadron colliders, require combining higher-order perturbative calculations with a controlled description of proton structure. Collinear factorization provides the standard framework for this separation, expressing hard cross sections as convolutions of perturbatively calculable partonic coefficients and nonperturbative parton distribution functions (PDFs)~\cite{Collins:2011zzd}. In kinematic regions with a pronounced hierarchy of scales, however, logarithmically enhanced terms can undermine the convergence of a fixed-order expansion. Their all-order resummation is therefore essential for quantitative tests of Quantum Chromodynamics (QCD).} In particular, at high energies, contributions enhanced by powers of $\alpha_s\ln(\hat{s}/Q^2)$ (with $\hat{s}$ the partonic center-of-mass energy squared and $\{Q\}$ denoting one or more process-typical hard scales)  become relevant and must be resummed. Such a regime, usually referred to as the Regge--Gribov (or semihard) regime, is characterized by the hierarchy $\hat{s}\gg \{Q^2\}\gg \Lambda_{\mathrm{QCD}}^2$,  and is expected to be described by the Balitsky--Fadin--Kuraev--Lipatov (BFKL) formalism~\cite{Fadin:1975cb,Kuraev:1977fs,Balitsky:1978ic,Fadin:1998py}, which systematically resums these energy logarithms at leading-logarithmic (LL) and next-to-leading-logarithmic (NLL) accuracy.

{A benchmark process for testing BFKL dynamics and higher-order corrections is the  Mueller--Navelet jet production~\cite{Mueller:1986ey}  in inclusive forward--backward hadroproduction. Two jets with hard transverse momenta are tagged with a large rapidity separation, while additional radiation is treated inclusively. The jet transverse momenta set the perturbative scales, and the wide rapidity interval enhances energy logarithms. Emissions between the tagged jets reduce their back-to-back correlation, making azimuthal moments and their ratios particularly sensitive probes of high-energy dynamics~\cite{Marquet:2007xx}.} Within the BFKL approach, the Mueller--Navelet cross section factorizes into two jet impact factors and the process-independent BFKL Green's function. A quantitative implementation is provided by the hybrid collinear and high-energy factorization (see, e.g., Refs.~\cite{Colferai:2010wu,Celiberto:2020wpk,Bolognino:2021mrc}). Collinear PDFs describe the incoming protons, while energy logarithms are resummed in the hard subprocess.  The NLL BFKL kernel, together with next-to-leading order (NLO) jet impact factors~\cite{Ivanov:2012ms,Colferai:2015zfa}, has enabled complete NLL studies of Mueller--Navelet production~\cite{Colferai:2010wu,Ducloue:2013hia,Ducloue:2013bva,Caporale:2014gpa,Celiberto:2015yba,Celiberto:2016ygs,Celiberto:2022gji}. In particular, azimuthal correlations in light-jet and light-hadron channels have  proved sensitive to the transverse-momentum selection. Asymmetric cuts, or disjoint momentum intervals that exclude the balanced Born configuration, can enhance the separation between high-energy resummed predictions and their fixed-order counterparts~\cite{Celiberto:2015yba,Celiberto:2020wpk}.

Previous studies have focused on Mueller--Navelet production in inclusive proton--proton collisions, where both incident protons dissociate and abundant additional particle production accompanies the dijet system. In recent years, however, forward proton detectors (FPDs) at the LHC---such as the ATLAS Forward Proton (AFP) detector~\cite{Adamczyk:2015cjy,Tasevsky:2015xya} and the Precision Proton Spectrometer (CT-PPS)~\cite{Albrow:2014lrm}---installed symmetrically about 210~m from the interaction point, has opened new avenues to investigate   the high-energy QCD in diffractive processes ~\cite{Enberg:2001ev, Goncalves:2015cik,  Luszczak:2011uh, Luszczak:2014cxa, Marquet:2012ra, Basso:2016uxf, Luszczak:2016csq, Goncalves:2018gca, BrennerMariotto:2018eef,  Goncalves:2019txs,   Goncalves:2020saa, Baldenegro:2022kvj,   Martins:2022dfg}, characterized by one (or both) intact proton(s) in the final state (for reviews on diffraction see, e.g., Refs.~\cite{Hebecker:1999ej,Schoeffel:2009aa,Albrow:2010yb}). In particular, Ref.~\cite{Marquet:2012ra}  has investigated the possibility of probing the BFKL dynamics in diffractive events characterized by two intact protons and two jets separated by a large rapidity gap (double diffractive jet - gap - jet events) and obtained promising results.

\begin{figure}[t]
  \centering
  \includegraphics[width=0.45\textwidth]{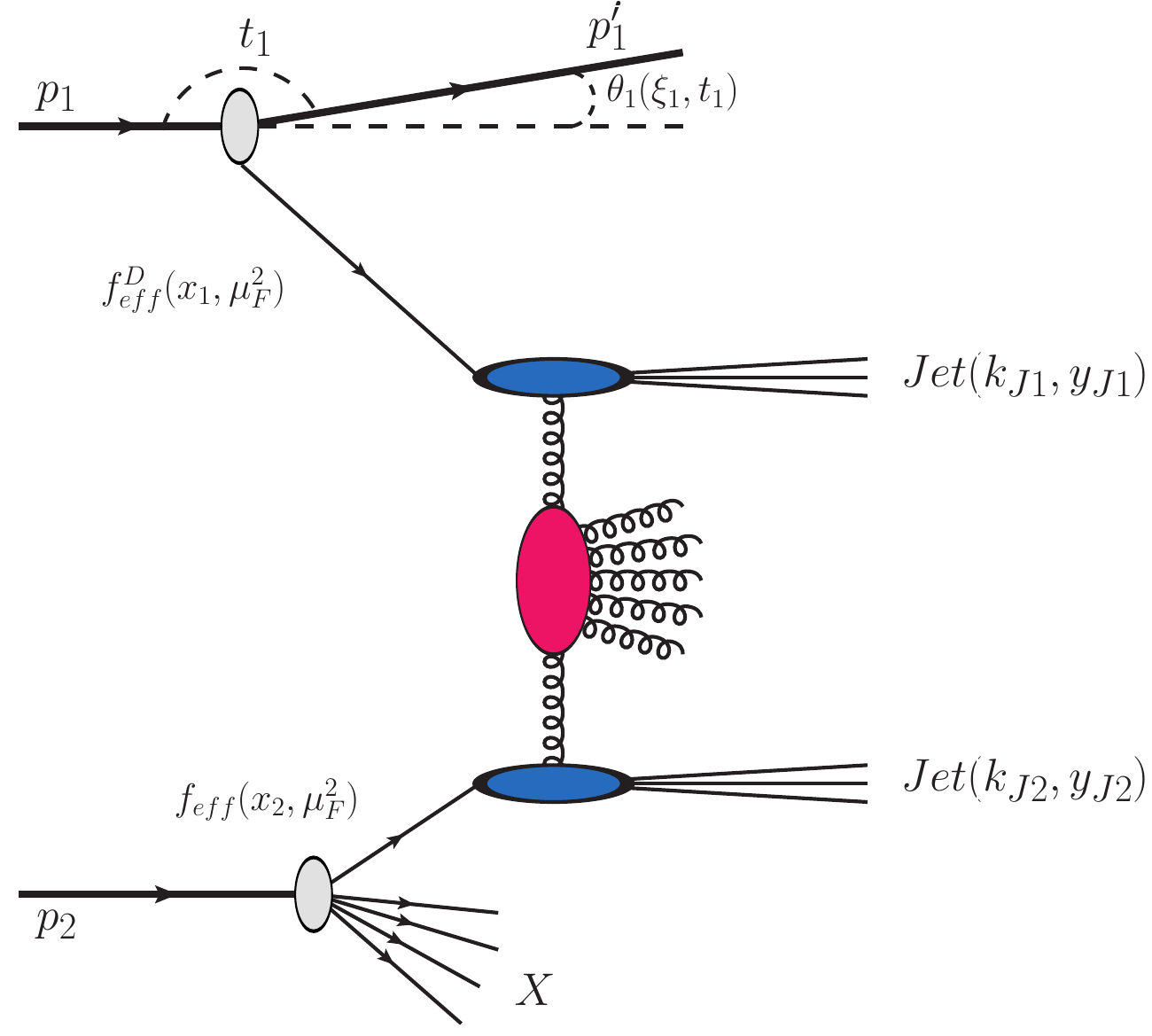}
  \includegraphics[width=0.45\textwidth]{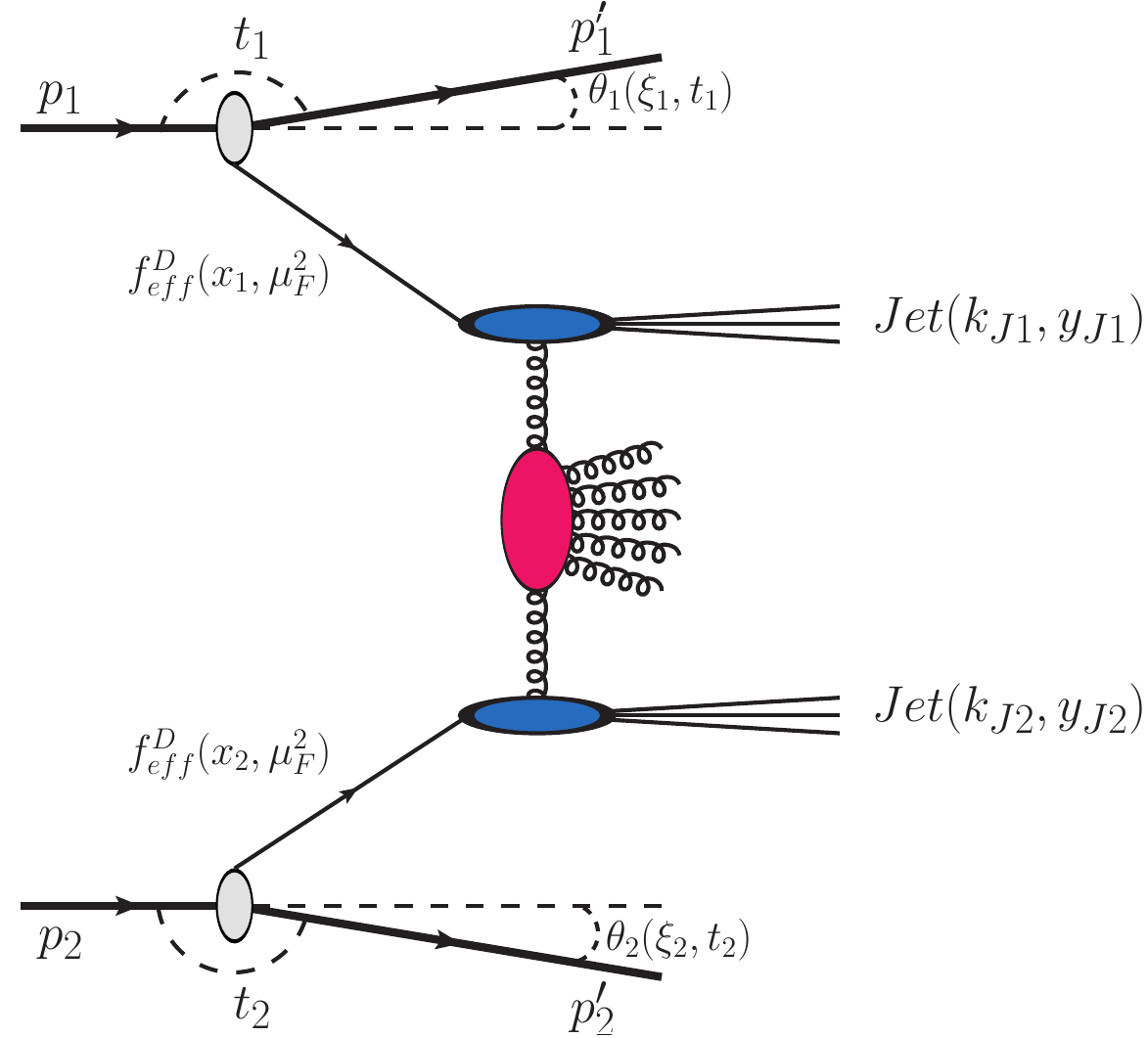}
\caption{Diagrammatic representation of Mueller--Navelet jet production process in single-diffractive (left) and double-diffractive (right) interactions. Gray blobs represent the effective diffractive ($f_{eff}^D$)  and inclusive ($f_{eff}$) proton collinear PDFs, dark blue blobs correspond to jet production impact factors and the BFKL gluon Green's function is represented in pink.}
\label{Fig:diagram_gen}
\end{figure}

Motivated by these theoretical, experimental and phenomenological developments, in this paper we propose the  study of Mueller--Navelet jets in diffractive processes, for which the final state is cleaner than in the typical inclusive case. In this analysis, we focus on the Mueller--Navelet process in single- and double-diffractive $pp$ collisions at a center-of-mass energy $\sqrt{s}=14~\mathrm{TeV}$, which are represented in Fig. \ref{Fig:diagram_gen}.  Compared to the inclusive case, Mueller--Navelet dijet production in single (double) diffractive interactions is characterized by the presence of one (two) rapidity gap(s) and one (two) intact proton(s) in the final state. This distinctive topology can be used to separate such events. {We denote the single- and double-proton diffractive channels by SD and DD, respectively. In this terminology, DD refers to inclusive double-Pomeron-exchange production with diffractive remnants, rather than dissociation of both protons or central exclusive dijet production. The diffractive gaps are adjacent to the outgoing protons, while radiation between the Mueller--Navelet jets remains inclusive. This distinguishes the present process from jet--gap--jet production.}
In our calculations, we use hybrid collinear and high-energy factorization, combining NLL BFKL resummation and NLO jet vertices with NLO diffractive parton distributions. We compare natural and BLM-optimized scales for rapidity and transverse-momentum spectra, azimuthal moments, and moment ratios, using symmetric and disjoint transverse-momentum windows. Our aim is to establish benchmarks for proton-tagged correlation studies, assess their sensitivity to higher-order effects, and identify which features survive normalization to the azimuthally averaged cross section under the assumed survival prescription.

The manuscript is structured as follows. Section~\ref{sec:formalism} introduces the model and the observables. Section~\ref{sec:results} discusses our predictions and their limitations, and Sec.~\ref{sec:summary} presents our conclusions.

\section{Formalism} 
\label{sec:formalism}
%==========================
  
In this section, we extend the hybrid formalism used to describe the Mueller--Navelet process in inclusive reactions to the case of single- and double-diffractive interactions. As we show below, this generalization can be achieved by introducing diffractive impact factors. The Green's function, on the other hand, is the same as in the inclusive case, whose description has been significantly improved over the last decade. Finally, we summarize the main ingredients entering our calculations.

%==========================
\subsection{{Kinematics and azimuthal observables}}
\label{ssec:formalism:kinematics}
%==========================

In our analysis of diffractive processes, we  consider the production of {two Mueller--Navelet jets characterized by hard transverse momenta, $k_i\equiv|\mathbf{k}_i|$, with $k_i^2\gg\Lambda_{\mathrm{QCD}}^2$ and $k_{i\perp}^2=-k_i^2$} and large separation in rapidity, 
\begin{equation}
    \Delta Y\equiv y_1-y_2=\ln \frac{x_1 x_2 s}{|\mathbf{k}_{1}||\mathbf{k}_{2}|} \,\,,
\end{equation}
where $x_{1,2}$ are the jet longitudinal fractions, which  in the center-of-mass frame are given by
\begin{equation}
   x_{1,2}=\frac{|\mathbf{k}_{1,2}|}{\sqrt{s}}e^{\pm y_{1,2}}\,\,.
\end{equation}
{Within the hybrid factorization,} the cross section for the Mueller--Navelet process in the single-diffractive $pp$ collisions, described by the reaction
\begin{equation}
    p(p_1)+p(p_2)\rightarrow p(p_1^\prime)+{\rm Jet}(k_1, y_1)+{\rm Jet}(k_2,y_2)+X
\end{equation}
 will be expressed by
\begin{equation}
    \frac{\rm d\sigma^{\text{SD}}}{\text{d}x_1 \text{d}x_2 \text{d}^2\mathbf{k}_1\text{d}^2\mathbf{k}_2}= \sum_{\alpha, \beta=q, \bar{q}, g}\int_0^1\text{d}x_a\int_0^1 \text{d}x_b f_\alpha^{\rm D}(x_a, \mu_F^2)f_\beta(x_b, \mu_F^2)\frac{\text{d} \hat{\sigma}_{\alpha,\beta}(\hat{s}, \mu_F^2)}{\text{d}x_1 \text{d}x_2 \text{d}^2\mathbf{k}_1\text{d}^2\mathbf{k}_2} \,\,.
\end{equation}
On the other hand, the  double-diffractive reaction
\begin{equation}
    p(p_1)+p(p_2)\rightarrow p(p_1^\prime)+{\rm Jet}(k_1, y_1)+{\rm Jet}(k_2,y_2)+p(p_2^\prime)+X
\end{equation}
will be given by
\begin{equation}
    \frac{\rm d\sigma^{\text{DD}}}{\text{d}x_1 \text{d}x_2 \text{d}^2\mathbf{k}_1\text{d}^2\mathbf{k}_2}= \sum_{\alpha, \beta=q, \bar{q}, g}\int_0^1\text{d}x_a\int_0^1 \text{d}x_b f_\alpha^{\rm D}(x_a, \mu_F^2)f_\beta^{\rm D}(x_b, \mu_F^2)\frac{\text{d} \hat{\sigma}_{\alpha,\beta}(\hat{s}, \mu_F^2)}{\text{d}x_1 \text{d}x_2 \text{d}^2\mathbf{k}_1\text{d}^2\mathbf{k}_2} \,\,.
\end{equation}
In these expressions, the $(\alpha,\beta)$ indices run over quarks, antiquarks and gluons, $x_{a,b}$ are the longitudinal fractions of the partons involved in the hard subprocess, $\mu_F$ is the factorization scale, $\hat{s} = x_a x_b s$ is the squared center-of-mass energy of the parton-parton collision subprocess  and $\text{d} \hat{\sigma}_{\alpha,\beta}(\hat{s}, \mu_F^2)$ is the partonic cross section. Moreover, $f_i(x,\mu_F^2)$ denote the {\it inclusive} proton PDFs, obtained by different groups by performing a global analysis of the current experimental data for collision processes where a proton is involved. In contrast, the quantities $f^D_i(x,\mu_F^2)$ represent the {\it diffractive} PDFs, which can be interpreted as conditional probabilities for finding partons in the proton  under the specific constraint that it remains intact after the hard scattering interaction. 
{These distributions obey DGLAP evolution, as do the inclusive PDFs. Their universality is established for hard diffractive DIS~\cite{Collins:1997sr}. On the other hand, their application to diffractive hadron--hadron collisions requires a phenomenological treatment of factorization breaking, discussed below.}

Following {Refs.~\cite{Caporale:2014gpa,Celiberto:2020wpk}}, we will express the Mueller--Navelet cross sections as a Fourier sum of the azimuthal-angle coefficients. It implies that the single and double-diffractive cross sections will be given by
\begin{equation}
    \frac{\text{d} \sigma^{\text{SD(DD)}}}{\text{d}y_1 \text{d}y_2 \text{d}\mathbf{k}_1 \text{d}\mathbf{k}_2 \text{d}\varphi_1 \text{d}\varphi_2}=\frac{1}{(2\pi)^2}\left[\mathcal{C}^{\text{SD(DD)}}_0+2\sum_{n=1}^\infty \cos (n\varphi)\mathcal{C}^{\text{SD(DD)}}_n\right]\,\,,
    \label{Eq:fullydif_coef}
\end{equation}
where {$\varphi=\varphi_1-\varphi_2-\pi$, so that back-to-back jets correspond to $\varphi=0$}, and the coefficients are defined by
\begin{equation}
\begin{split}
\mathcal{C}_n^{\text{SD(DD)}}&= \int_0^{2\pi}\text{d}\varphi_1\int_0^{2\pi}\text{d}\varphi_2\cos({n\varphi})
\,
\frac{\text{d} \sigma^{\text{SD(DD)}}}{\text{d}y_1 \text{d}y_2 \text{d}\mathbf{k}_1 \text{d}\mathbf{k}_2 \text{d}\varphi_1 \text{d}\varphi_2} \,\,.
\end{split}
\end{equation}
{In particular, $\mathcal{C}_0^{\text{SD(DD)}}$ is the azimuthally integrated cross section, obtained by integrating over both jet azimuthal angles while keeping the jet rapidities and transverse-momentum magnitudes fixed.}

{The single-jet transverse-momentum distribution depends only on the zeroth harmonic and is obtained by integrating $\mathcal{C}_0^{\text{SD(DD)}}$ over the remaining accepted phase space:} 
\begin{equation}
\frac{\text{d}\sigma^{\text{SD(DD)}}(\mathbf{k}_1,s)}{\text{d}\mathbf{k}_1}=\int_{k_2^{\text{min}}}^{k_2^{\text{max}}}\text{d}\mathbf{k}_2\int_{\Delta Y^{\text{min}}}^{\Delta Y^{\text{max}}}\text{d}\Delta Y\int_{y_1^{\text{min}}}^{y_1^{\text{max}}}\text{d}y_1\int_{y_2^{\text{min}}}^{y_2^{\text{max}}}\text{d}y_2\delta(\Delta Y-(y_1-y_2))\mathcal{C}^{\text{SD(DD)}}_{0}\,\,.
\end{equation}
{The normalized azimuthal distribution involves the higher harmonics through the ratios $C_n/C_0$:}
\begin{equation}
    \frac{1}{\sigma^{\text{SD(DD)}}}\frac{\text{d}\sigma^{\text{SD(DD)}}(\varphi,s)}{ \text{d}\varphi}=\frac{1}{\pi}\left[\frac{1}{2}+\sum_{n=1}^\infty\langle\cos(n\varphi)\rangle \cos(n\varphi)\right], \qquad \langle\cos(n\varphi)\rangle=\frac{C_n^{\text{SD(DD)}}}{C_0^{\text{SD(DD)}}} \,\,,
    \label{eq. 10}
\end{equation}
where the integration limits are defined by the kinematic cuts used by the experimental collaborations and  is defined on the range $-\pi\leq\varphi\leq\pi$. 
The coefficients $C_n$, as distinct from the fully differential $\mathcal{C}_n$, are obtained by integrating over the accepted jet phase space:
\begin{equation}
 {
 C_n^{{\rm A}}(\Delta Y)=\int_{\mathrm{cuts}}\text{d}k_1\,\text{d}k_2\,\text{d}y_1\,\text{d}y_2\,
 \delta\bigl(\Delta Y-y_1+y_2\bigr)\mathcal{C}_n^{{\rm A}},
 \qquad {\rm A}=\mathrm{SD},\mathrm{DD}.
 }
 \label{eq:integratedCn}
\end{equation}
{Thus $C_0=\text{d}\sigma/\text{d}\Delta Y$, while $C_n/C_0=\langle\cos(n\varphi)\rangle$ at fixed separation. 
For observables integrated over a rapidity bin, the same bin integration is applied to the numerator and denominator.}

%==========================
\subsection{{Hybrid factorization setup}}
\label{ssec:formalism:HyF}
%==========================

For single diffractive processes, the angular coefficients are given, in the $\overline{\text{MS}}$ renormalization scheme, by
\begin{equation}
\begin{split}
\mathcal{C}_n^{\text{SD}}&=\frac{e^{\Delta Y}}{s}\int_{-\infty}^{\infty}\text{d}\nu e^{\Delta Y \bar{\alpha}_s(\mu_R^2)\chi^{\text{NLO}}(n, \nu)} (\alpha_s(\mu_R^2))^2 \tilde{c}_{J_1}^\text{D}(n, \nu, |\mathbf{k}_1|, x_1)[\tilde{c}^{\text{I}}_{J_2}(n, \nu, |\mathbf{k}_2|, x_2)]^*
\end{split} \,\,,
\end{equation}
where $\bar{\alpha}_s(\mu_R^2) = {\alpha}_s(\mu_R^2) N_c/\pi$ ($N_c$ is the number of colors),  $\chi^{\text{NLO}}(n, \nu)$ is the NLO BFKL kernel and the quantities $\tilde{c}_{J_1}^\text{D}$ and $\tilde{c}^{\text{I}}_{J_2}$ are the diffractive and inclusive forward-jet NLO impact factors, respectively (see below). On the other hand, for double-diffractive process, the angular coefficients are expressed by  
\begin{equation}
\begin{split}
\mathcal{C}_n^{\text{DD}}&=\frac{e^{\Delta Y}}{s}\int_{-\infty}^{\infty}\text{d}\nu e^{\Delta Y \bar{\alpha}_s(\mu_R^2)\chi^{\text{NLO}}(n, \nu)} (\alpha_s(\mu_R^2))^2\tilde{c}_{J_1}^\text{D}(n, \nu, |\mathbf{k}_1|, x_1)[\tilde{c}^\text{D}_{J_2}(n, \nu, |\mathbf{k}_2|, x_2)]^*
\end{split} \,\,.
\end{equation}
{We denote by NLL/NLO$^+$ the exponentiated NLL Green's function combined with the unexpanded product of NLO jet impact factors\cite{Celiberto:2022gji}. 
This prescription retains selected terms beyond strict NLL accuracy. LL/LO denotes the corresponding leading-logarithmic kernel and LO jet vertices.}
In what follows, we will present the ingredients needed to estimate the angular coefficients for single and double-diffractive processes. 

As in Refs.~\cite{Ciafaloni:1998gs,Caporale:2014gpa}, we will assume that the BFKL kernel embodies the NLL resummation of energy logarithms and is given by
\begin{equation}
    \chi^{\text{NLO}}(n, \nu)=\chi^{\text{LO}}(n, \nu)+\bar{\alpha}_s(\mu_R)\hat{\chi}(n,\nu)
\end{equation}
where the eigenvalues of the LO BFKL kernel are
\begin{equation}
    \chi^{\text{LO}}(n, \nu)=2\psi(1)-2\text{Re}\left[\psi\left(\frac{n+1}{2}+i\nu\right)\right], \qquad \psi(z)\equiv \Gamma^\prime(z)/\Gamma(z).
\end{equation}
On the other hand, the NLO corrections are given by
\begin{equation}
    \hat{\chi}(n,\nu)=\bar{\chi}(n,\nu)+\frac{\beta_0}{8N_c}\chi^{\text{LO}}(n,\nu)\left[-\chi^{\text{LO}}(n,\nu)+\frac{10}{3}+2\ln\frac{\mu^2_R}{|\mathbf{k}_1||\mathbf{k}_2|}\right]
\end{equation}
with the auxiliary functions being
\begin{equation}
\begin{split}
&\bar{\chi}(n,\nu)
= -\frac{1}{4}\Bigg\{\frac{\pi^2-4}{3}\,\chi^{\text{LO}}(n,\nu)-6\zeta(3)-\chi''^{\text{LO}}(n,\nu)
+2\phi(n,\nu)+2\phi(n,-\nu)\\&+\frac{\pi^2\sinh(\pi\nu)}
{2\nu\cosh^2(\pi\nu)}\Bigg[
\left(3+\left(1+\frac{n_f}{N_c^3}\right)
\frac{11+12\nu^2}{16(1+\nu^2)}
\right)\delta_{n0}-\left(1+\frac{n_f}{N_c^3}\right)\frac{1+4\nu^2}{32(1+\nu^2)}
\delta_{n2}\Bigg]\Bigg\},
\end{split}
\end{equation}
\begin{equation}
\begin{aligned}
\phi(n,\nu)&= \sum_{k=0}^{\infty}
\frac{(-1)^{k+1}}{k + (n+1)/2 + i\nu}
\left\{
\psi'(k+n+1) - \psi'(k+1)\right.
\\
&\left.
+(-1)^{k+1}
\left[
\beta_{\psi}(k+n+1) + \beta_{\psi}(k+1)
\right]
-\frac{\psi(k+n+1) - \psi(k+1)}
{k + (n+1)/2 + i\nu}
\right\},
\end{aligned}
\end{equation}
and
\begin{equation}
\beta_{\psi}(z)
= \frac{1}{4}
\left[
\psi'\!\left(\frac{z+1}{2}\right)
-
\psi'\!\left(\frac{z}{2}\right)
\right].
\end{equation}

The {\it inclusive} forward-jet NLO impact factors take the following form
\begin{equation}
    \tilde{c}^{\text{I}}_{J_{1,2}}(n, \nu, |\mathbf{k}_{1,2}|, x_{1,2})=c^{\text{I}}_{J_{1,2}}+\bar{\alpha}_s(\mu_R^2)\hat{c}^{\text{I}}_{J_{1,2}}
\end{equation}
where the first term characterizes the LO contribution, which is given by
\begin{equation}
    c^{\text{I}}_{J_{1,2}}(n,\nu, |\mathbf{k}_{1,2}|, x_{1,2})=2\sqrt{\frac{C_F}{C_A}}{\bigl(|\mathbf{k}_{1,2}|^2\bigr)^{i\nu-1/2}}f_{\text{eff}}(x_{1,2}, \mu_F^2) \,\,,
\end{equation}
with {$C_F=(N_c^2-1)/(2N_c)$ and $C_A=N_c$ being the quark and gluon quadratic Casimir factors, respectively}, and the effective inclusive parton distribution is defined as follows
\begin{equation}
    f_{\text{eff}}(x_{1,2}, \mu_F^2)=\frac{C_A}{C_F}f_g(x_{1,2}, \mu_F^2)+\sum_{\alpha=q, \bar{q}}f_\alpha(x_{1,2}, \mu_F^2)
\end{equation}
The expression for the NLO correction, $\hat{c}^{\rm I}_{J_{1,2}}$, is presented in Ref.~\cite{Ivanov:2012ms}. 
We have that the impact factors $\tilde{c}_{J_{1,2}}$ encode the inclusive  PDFs, which satisfy the DGLAP evolution equations. 
We will assume that the {\it diffractive} forward-jet NLO impact factors can be obtained from the inclusive one using the prescription $f_{\text{eff}}(x_{1,2}, \mu_F^2) \rightarrow f^D_{\text{eff}}(x_{1,2}, \mu_F^2)$, with the effective diffractive PDF being given by
\begin{equation}
    f^D_{\text{eff}}(x_{1,2}, \mu_F^2)=\frac{C_A}{C_F}f^D_g(x_{1,2}, \mu_F^2)+\sum_{\alpha=q, \bar{q}}f^D_\alpha(x_{1,2}, \mu_F^2)\,\,,
\end{equation}
where $f^D_g$ and $f^D_q$ are the gluon and quark diffractive PDFs. {The replacement $f_{\mathrm{eff}}\to f_{\mathrm{eff}}^D$ applies directly to the LO jet impact factor. At NLO, this prescription is understood as the replacement $f_i(x,\mu_F^2)\to f_i^D(x,\mu_F^2)$ for each quark, antiquark, and gluon distribution throughout the longitudinal convolutions of the inclusive NLO jet vertex~\cite{Ivanov:2012ms}. This defines the diffractive vertex within the factorized hard-scattering ansatz adopted here.}

\begin{figure}[t]
  \centering
  \includegraphics[width=0.45\textwidth]{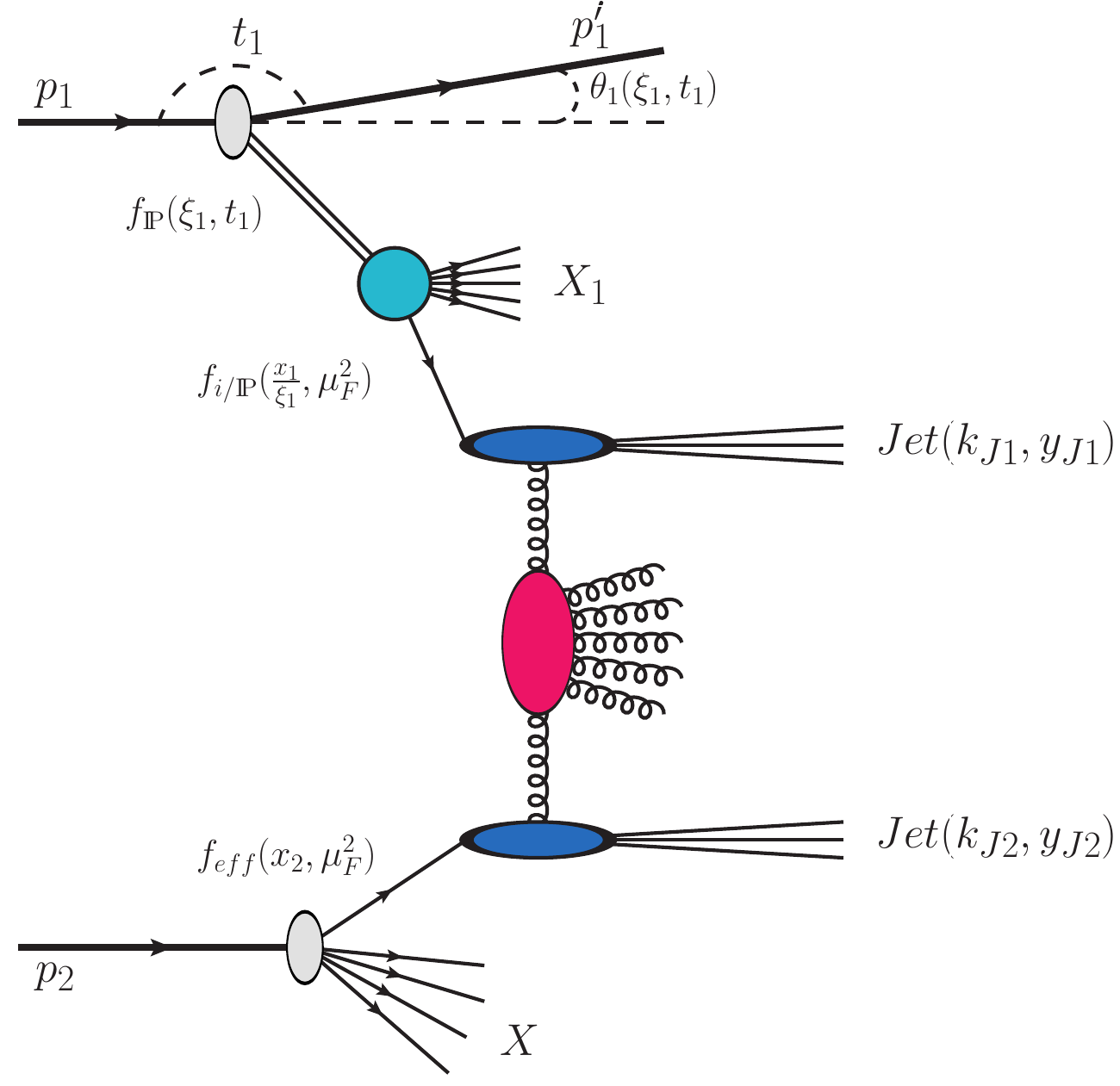}
  \includegraphics[width=0.45\textwidth]{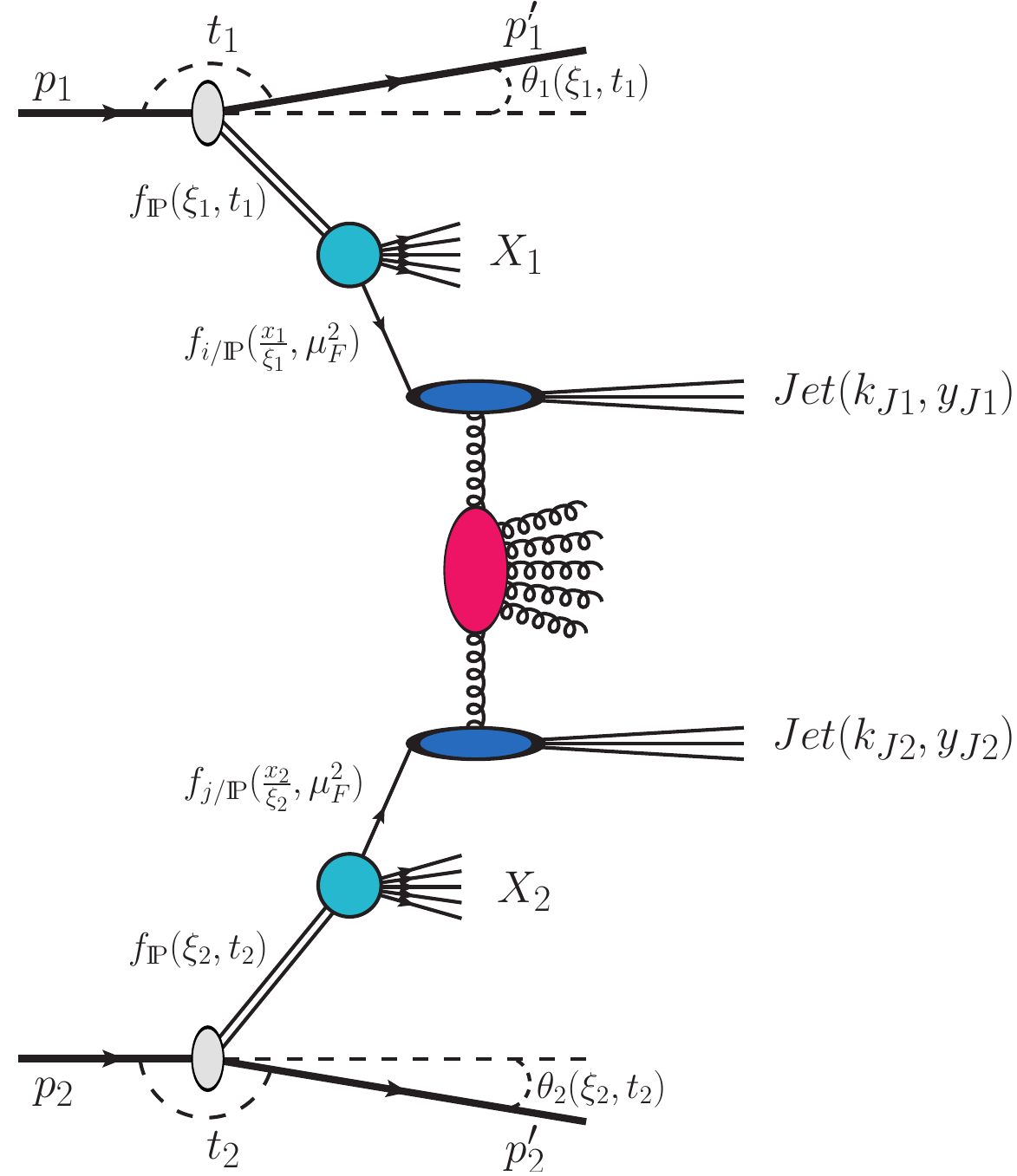}
\caption{Diagrammatic representation of Mueller-Navelet jet production process for single-diffractive (left) and double-diffractive (right) interactions in the Resolved Pomeron model.}
\label{Fig:diagram_pom}
\end{figure}

As usual in the literature, we will describe these diffractive PDFs using the resolved Pomeron model~\cite{Ingelman:1984ns} 
In this model, the diffractive gluon distribution in the proton,
$f^D_g (x,\mu^2)$, is defined as a convolution of the Pomeron flux emitted by the
proton $f_{I\!\!P}(\xi)$, where $\xi$ is the fraction of energy lost by the intact proton, and the gluon distribution in the Pomeron 
$f_{g/I\!\!P}(\beta, \mu^2)$,  where $\beta$ is the momentum fraction carried by
the struck parton inside the Pomeron. As a consequence, the Mueller--Navelet process for single and double diffractive interactions will be represented in this model as in Fig.~\ref{Fig:diagram_pom}, where $X_i$ are the Pomeron remnants. 
The Pomeron flux is given by $f_{I\!\!P}(\xi)= \int_{t_{min}}^{t_{max}} \text{d}t f_{\pom/p}(\xi, t)$, where $f_{\pom/p}(\xi, t) = A_{\pom} \cdot \frac{e^{\mathcal{B}_{\pom} t}}{\xi^{2\alpha_{\pom} (t)-1}}$, 
$t_{\text{max}}\simeq-\frac{m_p^2\xi^2}{1-\xi}$ is the maximum kinematically accessible value of $t$  and  $ t_{\text{min}}=-1.0\text{ GeV}^{2} $ is the limit of the measurement. 
The Pomeron flux factor is motivated by the Regge theory, where the Pomeron
trajectory is assumed to be linear, $\alpha_{\pom} (t)= \alpha_{\pom} (0) + \alpha_{\pom}^\prime t$, and the parameters $\mathcal{B}_{\pom}$, $\alpha_{\pom}^\prime$ and their
uncertainties are obtained from fits to H1 data~\cite{H1:2006zyl}.
The diffractive gluon distribution is then given by
\begin{eqnarray}
{ f_g^D(x,\mu^2)}={ \int \frac{\text{d}\xi}{\xi} 
\,
f_{I\!\!P}(\xi) 
\,
f_{g/I\!\!P}\left(\frac{x}{\xi}, \mu^2\right)} \,\,.
\label{Eq:difPDF}
\end{eqnarray}
A similar definition can be established for the diffractive quark and antiquark distributions. 
{For a proton momentum-loss interval $\xi_{\min}<\xi<\xi_{\max}$, Eq.~(\ref{Eq:difPDF}) is integrated over $\max(x,\xi_{\min})\leq\xi\leq\xi_{\max}$ and vanishes for $x>\xi_{\max}$. 
This implements $\beta=x/\xi\leq1$, also for the parton fractions entering the NLO convolutions.}

In our study, we will consider the  diffractive PDFs obtained in Ref.~\cite{Goharipour:2018yov}, denoted hereafter GKG18-DPDFs, obtained from a global analysis of HERA diffractive DIS data for the reduced cross section. In particular, we will consider the Fit A scenario, but we have verified that similar results are obtained using the Fit B. The GKG18-DPDFs were determined at NLO in perturbative QCD, and the data used in the global analysis cover a wide range of $\beta$, $\xi$, and $Q^2$ kinematics. Moreover, this parameterization makes the corresponding optimized Hessian error analysis available, allowing the fitted DPDF uncertainties to be propagated to the observables. This contribution must be distinguished from perturbative scale variations and the uncertainty associated with gap survival. 

All results presented in this work use the central GKG18 set, and the uncertainty bands shown in the figures do not include DPDF uncertainties. We nevertheless estimated their impact on the observables using the GKG18 Hessian error sets. For $d\sigma/d\Delta Y$ at $\sqrt{s}=14~\mathrm{TeV}$, the DPDF uncertainty (relative to the central prediction) is about 5\% at $\Delta Y=3$ and increases to 6--8\% at $\Delta Y=8$ in the single-diffractive case. In the double-diffractive case, it is about 9\% at $\Delta Y=3$ and reaches 13--20\% at $\Delta Y=8$, since both DPDFs vary coherently. These values are nearly identical for the CT-PPS and AFP acceptances, depend only mildly on the renormalization-scale choice, and remain well below the scale-variation uncertainty included in our calculations. Additionally, we have verified that in the ratios $C_n/C_0$, the DPDF dependence cancels almost completely. Thus, DPDF uncertainties mainly affect the overall normalization of the cross sections, while the azimuthal-correlation observables are essentially insensitive to them.

%\textcolor{red}{The Pomeron flux normalization must be matched to the convention of the fitted DPDFs. Subleading Reggeon exchange, included in the GKG18 analysis, also requires a consistent prescription when the integration extends to larger values of $\xi$.}

%==========================
\subsection{{Scale optimization and gap survival}}
\label{ssec:formalism:scale_opt}
%==========================

Previous studies of Mueller--Navelet jets have demonstrated the presence of resummation instabilities generated by the weight of NLL corrections, which imply that the differential cross sections can reach negative values for large values of the rapidity interval between jets. {One possibility to improve the perturbative stability is the BLM method for scale optimization,} which prescribes that the optimal value for the renormalization scale, denoted as $\mu_R^{\text{BLM}}$, is the one at which all the nonconformal, $\beta_0$-dependent terms entering the analytic structure of a given observable {vanish at the stated accuracy}. {Such a procedure can, in principle, be applied in different renormalization schemes.} Here we follow the prescription proposed in Refs.~\cite{Brodsky:1998kn,Caporale:2015uva}, where the BLM procedure is applied after first transforming the MOM scheme. 
Therefore, in what follows, as our first step, we will perform the finite transformation from the $\overline{\text{MS}}$ scheme to the MOM one. We have that the strong coupling in these schemes are related by
\begin{equation}
   \alpha_s^{\overline{\rm MS}}(\mu_R^{2})=\alpha_s^{\rm MOM}(\mu_R^{2})\left(1+\frac{T}{\pi}\alpha_s^{\rm MOM}(\mu_R^{2})\right), \qquad T=T^{\beta}+T^{\text{conf}}
\end{equation}
with
\begin{equation}
    T^\beta=-\left(\frac{1}{2}+\frac{I}{3}\right)\beta_0,
\end{equation}
\begin{equation}
    T^{\text{conf}}=\frac{C_A}{8}\left[\frac{17}{2}I+\frac{3}{2}(I-1){\xi_{\mathrm{MOM}}}+\left(1-\frac{I}{3}\right){\xi_{\mathrm{MOM}}}^2-\frac{1}{6}{\xi_{\mathrm{MOM}}}^3\right] \,\,,
\end{equation}
where
$I=-2\int_0^1\text{d}x\frac{\ln x}{x^2-x+1}\simeq 2.3439$, and the gauge parameter ${\xi_{\mathrm{MOM}}}$ is fixed to zero in the following. In order to find the BLM scale for a given angular coefficient, one has to solve the following integral equation
\begin{equation}
\int_{k_1^{\text{min}}}^{k_1^{\text{max}}}{\text{d}k_1}\int_{k_2^{\text{min}}}^{k_2^{\text{max}}}{\text{d}k_2}\int_{y_1^{\text{min}}}^{y_1^{\text{max}}}\text{d}y_1\int_{y_2^{\text{min}}}^{y_2^{\text{max}}}\text{d}y_2\delta(\Delta Y-(y_1-y_2))\mathcal{C}_n^{[\beta]}=0 \,\,,
\end{equation}
where 
\begin{equation}
\begin{split}
    \mathcal{C}_n^{[\beta]}&\propto \int_{-\infty}^{\infty}\text{d}\nu e^{\Delta Y\bar{\alpha}_s^{\rm MOM}(\mu_R^{\text{BLM } 2})\chi^{\text{LO}}(n,\nu)}c_{J_1}^{\rm D,I}(n,\nu,|\mathbf{k}_1|,x_1 )[c_{J_2}^{\rm D,I}(n,\nu,|\mathbf{k}_2|,x_2 )]^*\\&\times\left[\hat{f}(\nu)+\bar{\alpha}^{\rm MOM}_s(\mu_R^{\text{BLM } 2})\Delta Y \frac{\chi(n,\nu)}{2}\left(-\frac{\chi(n,\nu)}{2}+\hat{f}(\nu)\right)\right],
\end{split}
\end{equation}
and
\begin{equation}
    \hat{f}(\nu)= -\frac{1+4I}{3}+2\ln\frac{\mu_R^{\text{BLM}}}{\mu_N}. 
\end{equation}
{Here $\mu_N=\sqrt{k_1k_2}$ is the reference scale unless otherwise stated. For completeness, we also compare these results with those derived assuming $\mu_N=k_1+k_2$. The factorization scale is set equal to the chosen renormalization scale. The BLM solution depends on the conformal spin, rapidity interval, and phase-space weighting~\cite{Caporale:2015uva}, and its use does not remove the uncertainty from uncalculated higher orders.} The $\beta_0$-dependent terms of the NLO impact factors are expressed universally through the LO ones~\cite{Caporale:2015uva}. Hence, the collinear inputs enter the BLM condition only through the products $c_{J_1}[c_{J_2}]^*$, which contain one DPDF and one inclusive PDF for SD production, and DPDFs in both legs for DD production.

Using the resulting BLM scale, the angular coefficients in the MOM scheme for single and double-diffractive processes will be given by
\begin{equation}
\begin{split}
&\mathcal{C}_{n, \rm BLM\text{-}MOM}^{\text{SD}}=\frac{e^{\Delta Y}}{s}\int_{-\infty}^{\infty}\text{d}\nu e^{\Delta Y \bar{\alpha}^{\rm MOM}_s(\mu_R^{\text{BLM }2})\tilde{\chi}^{\rm NLO}(n, \nu)}{ (\alpha^{\rm MOM}_s}(\mu_R^{\text{BLM }2}))^2\\&\times\left\{\tilde{c}_{J_1}^\text{D}(n, \nu, |\mathbf{k}_1|, x_1)[\tilde{c}^\text{I}_{J_2}(n, \nu, |\mathbf{k}_2|, x_2)]^*+\frac{2\alpha_s^{\rm MOM}(\mu_R^{\text{BLM }2})}{\pi}T^{\rm conf}c_{J_{1}}^{\rm D}[c^\text{I}_{J_{2}}]^*\right\}
\end{split}
\label{Eq:CsdMOM}
\end{equation}
and
\begin{equation}
\begin{split}
&\mathcal{C}_{n, \rm BLM\text{-}MOM}^{\text{DD}}=\frac{e^{\Delta Y}}{s}\int_{-\infty}^{\infty}\text{d}\nu e^{\Delta Y \bar{\alpha}^{\rm MOM}_s(\mu_R^{\text{BLM }2})\tilde{\chi}^{\rm NLO}(n, \nu)}{ (\alpha^{\rm MOM}_s}(\mu_R^{\text{BLM }2}))^2\\&\times\left\{\tilde{c}_{J_1}^\text{D}(n, \nu, |\mathbf{k}_1|, x_1)[\tilde{c}_{J_2}^\text{D}(n, \nu, |\mathbf{k}_2|, x_2)]^*+\frac{2\alpha_s^{\rm MOM}(\mu_R^{\text{BLM }2})}{\pi}T^{\rm conf}c_{J_{1}}^{\rm D}[c_{J_{2}}^{\rm D}]^*\right\}
\end{split}
\label{Eq:CddMOM}
\end{equation}
with the NLO BFKL characteristic function being given by
\begin{equation}
    \tilde{\chi}^{\rm NLO}(n, \nu)=\chi^{\rm LO}(n,\nu)+\bar{\alpha}_s^{\rm MOM}(\mu_R^{\text{BLM }2})\left[\bar\chi(n,\nu)+\frac{T^{\rm conf}}{3}\chi^{\rm LO}(n,\nu) \right] \,\,.
\end{equation}
Moreover, the NLO impact factors will be expressed as follows
\begin{equation}
    \tilde{c}^{\rm D, I}(n,\nu, |\mathbf{k}_{1,2}|, x_{1,2})=c_{J_{1,2}}^{\rm D,I}+\bar\alpha_s^{\rm MOM}(\mu_R^\text{BLM 2})\bar c_{J_{1,2}}^{\rm D, I} \,\,,
\end{equation}
with
\begin{equation}
    \bar c_{J_{1,2}}^{\rm D, I}=\hat c_{J_{1,2}}^{\rm D, I}+\frac{\beta_0}{4N_c}\left[\pm i\frac{\text{d}}{\text{d}\nu}+\left(\ln\mu_R^{\text{BLM 2}} +\frac{5}{3}\right)\right]c_{J_{1,2}}^{\rm D,I} \,\,.
\end{equation}
Finally, the transition back to the $\overline{\text{MS}}$ renormalization scheme can be performed by making the following substitutions in Eqs. (\ref{Eq:CsdMOM}) and (\ref{Eq:CddMOM})
\begin{equation}
    \alpha_s^{\rm MOM}(\mu_R^{\text{BLM 2}})\rightarrow \alpha_s^{\overline{\rm MS}}(\mu_R^{\text{BLM 2}}), \qquad T^{\rm conf}\rightarrow -T^\beta.
\end{equation}
In what follows, the  NLO predictions derived using this prescription will be denoted by $\text{BLM}$-$\overline{\text{MS}}$. It is important to emphasize that {the BLM-optimized coefficients retain the unexpanded product of NLO jet impact factors, consistently with the NLL/NLO$^+$ prescription introduced above.}

 The cross sections for the Mueller--Navelet process in diffractive interactions, as discussed above, are written {within a factorized hard-scattering ansatz}. However, it is well known that factorization is violated for diffraction in hadronic collisions \cite{Collins:1997sr}, due to additional soft interactions between the incident protons that lead to extra particle production and may destroy the rapidity gaps in the final state \cite{Bjorken:1992er}. These corrections are nonperturbative in nature, which makes their size difficult to treat and quantify (for reviews see Refs.~\cite{Khoze:2014aca,Gotsman:2014pwa,Rasmussen:2015qgr}). A common assumption in the literature is that the hard process occurs on a short enough time scale that the physics responsible for the additional particles can be factorized. Consequently, these absorption effects are often parametrized by a multiplicative factor, identified with the average rapidity-gap survival probability, $S^2$. The factor $S^2$ can be interpreted as the probability that a scattered proton does not dissociate due to secondary interactions. In recent years, $S^2$ has been computed in different approaches, leading to distinct predictions (see, e.g., Ref.~\cite{Ryskin:2009qf}). As in previous studies of single- and double-diffractive production \cite{Goncalves:2015cik,Luszczak:2011uh,Luszczak:2014cxa,Goncalves:2018gca,BrennerMariotto:2018eef,Goncalves:2019txs,Goncalves:2020saa,Martins:2022dfg}, we adopt this simplified treatment and take $S^2=0.06\,(0.02)$ for single (double) diffractive interactions, {as benchmark values motivated by Ref.~\cite{Khoze:2000wk}}. 
It is important to stress, however, that both the magnitude and the energy dependence of the rapidity-gap survival probability remain open questions. Recent measurements of single-diffractive dijet production in proton-proton collisions at $\sqrt{s}=8\,\mathrm{TeV}$ \cite{CMS:2020dns} indicate {a model-dependent average $S^2=0.09\,\pm\,0.02$. This extraction does not directly determine the survival probability for the present selection at $14~\mathrm{TeV}$}. 
Therefore, our predictions for the normalization of Mueller--Navelet differential cross sections in diffractive interactions should be regarded as an educated guess, subject to the current theoretical uncertainty associated with soft interactions. For the azimuthal correlations, $\langle\cos(n\varphi)\rangle={C_n^{\text{SD(DD)}}}/{C_0^{\text{SD(DD)}}}$, {a common constant survival factor cancels exactly within each diffractive channel. However, it is important to note that some literature advocates for a kinematics-dependent survival probability~\cite{Khoze:2014aca,Gotsman:2014pwa,Rasmussen:2015qgr}. Given that the impact of this alternative modeling on predicted cross-section ratios is expected to be minimal, we are confident that our results for the azimuthal correlations accurately capture the primary characteristics of the observable. } 

%The SD and DD cross sections presented in Sec.~\ref{sec:results} include these factors.

%\begin{figure}[t]
%\centering
%\includegraphics[width=0.4\textwidth]{Results/GKG18_NLO_zg.pdf}
%  \includegraphics[width=0.4\textwidth]{Results/GKG18_NLO_zSigma.pdf}
%\caption{ The diffractive parton distribution functions (DPDFs) obtained from a QCD fit to the data, with the evolution starting at the input scale $Q_0^2 = 1.8 \text{ GeV}^2$}.
%\label{}
%\end{figure}

%==========================
\section{Results}
\label{sec:results}
%==========================

In this section, we present our predictions for the differential cross sections and azimuthal correlations for the Mueller--Navelet process in diffractive interactions in $pp$ collisions at $\sqrt{s}=14\,\mathrm{TeV}$. For the inclusive PDFs, we use the NNPDF4.0 set \cite{NNPDF:2021njg}, while for the diffractive case we use the GKG18 DPDFs (Fit~A). To obtain realistic predictions, we account for the CT-PPS acceptance, which allows the measurement of intact protons in the range $0.0001<\xi_{1,2}<0.17$. 
These cuts are included in the computation of the diffractive PDFs (see Eq.~(\ref{Eq:difPDF})). 
Results for the AFP acceptance are similar and are available upon request. Additionally,  SD results that will be presented in what follows refer to a single orientation, with proton~1 intact and $y_1>y_2$, so that the jet on the side of the intact proton is the one entering the diffractive impact factor.
The contribution with the opposite orientation can be obtained by interchanging the two proton sides. 

%The specification of our convention is important since recent ; the normalization convention must be specified when comparing with proton-tagged data.} For instance, the CMS-TOTEM measurement of Ref.~\cite{CMS:2020dns} averages the two orientations.

%==========================
\subsection{Kinematic configurations and scale choices}
\label{ssec:results:setup}
%==========================

Both jets are reconstructed in the CMS rapidity acceptance, $|y_{1,2}|<4.7$, with jet-cone radius $R=0.5$. We consider two configurations for the jet transverse momenta. The symmetric one, $35~\mathrm{GeV}<k_{1},k_{2}<60~\mathrm{GeV}$, matches the CMS analysis of Ref.~\cite{CMS:2016qng}. 
The asymmetric one, $35~\mathrm{GeV}<k_{1}<45~\mathrm{GeV}<k_{2}<60~\mathrm{GeV}$, excludes the Born configuration, in which the two jets are produced back to back with equal transverse momenta, $k_1=k_2$. The cross section is then driven by events with additional undetected radiation between the jets, which enhances the sensitivity to the high-energy resummation~\cite{Celiberto:2015yba,Celiberto:2020wpk}.
We consider three choices of the renormalization scale: the natural scale, $\mu_R=\sqrt{k_1k_2}$, and two BLM-optimized scales, $\mu_R^{\rm BLM}=C_{\mu_R}\mu_{N}$, obtained with the reference scale $\mu_{N}=\sqrt{k_1k_2}$ or $\mu_N=k_1+k_2$. In all cases the factorization scale is set equal to the renormalization one, $\mu_F=\mu_R$, and the LL/LO and NLL/NLO$^+$ predictions are evaluated at the same scales. The uncertainty bands are obtained by varying the central scale in the range $1/2\le C_{\mu}\le 2$ and include the Monte Carlo integration uncertainty.

A kinematic feature specific to the diffractive case shapes all the results discussed below. In the resolved-Pomeron model, the struck parton carries a fraction $x_a=\beta\,\xi\le\xi$ of the proton momentum. The longitudinal fraction of a jet emitted from the diffractive side therefore cannot exceed the maximum proton momentum loss accepted by the forward detectors, $x_J\le\xi_{\max}=0.17$.
Since $x_J=k_Je^{|y_J|}/\sqrt{s}$, this bound implies $|y_J|\lesssim\ln(\xi_{\max}\sqrt{s}/k_J)\simeq 4.2$ for $k_J=35$~GeV, which is more restrictive than the detector acceptance.
{As a consequence, the maximum rapidity separation is $\Delta Y_{\max}^{\mathrm{SD}}\simeq8.9$ for the SD orientation considered here. 
For DD production, both jet longitudinal fractions are constrained, giving
$\Delta Y_{\max}^{\mathrm{DD}}=\ln[\xi_{\max}^2s/(k_1^{\min}k_2^{\min})]$.
This yields $\Delta Y_{\max}^{\mathrm{DD}}\simeq8.44$ for the symmetric configuration and $\simeq8.19$ for the disjoint one. 
The DD predictions at $\Delta Y=8$ therefore probe a region particularly close to the kinematic endpoint in the disjoint configuration.}
Predictions close to these endpoints, where the DPDFs are probed near their kinematic limit, should be considered with caution.

%==========================
\subsection{BLM scales}
\label{ssec:results:BLM}
%==========================

\begin{figure}[t]
\centering

  \includegraphics[width=0.49\textwidth]{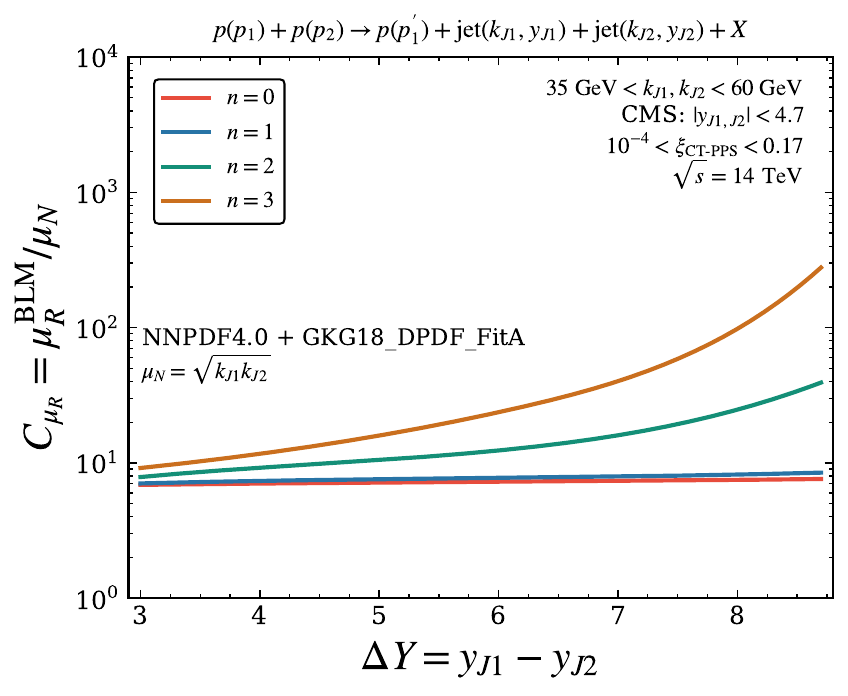}
  \includegraphics[width=0.49\textwidth]{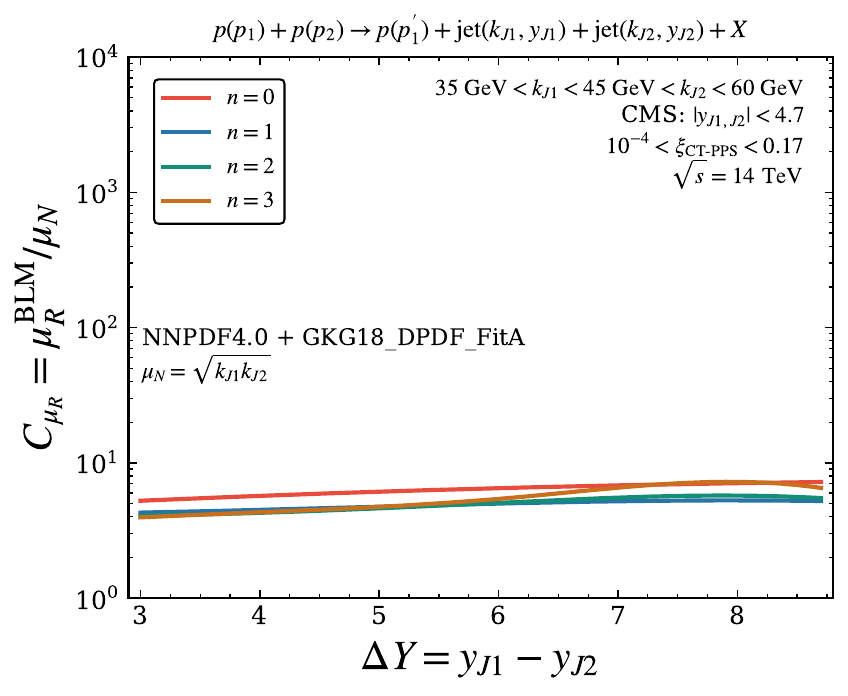}

  \vspace{0.40cm}

  \includegraphics[width=0.49\textwidth]{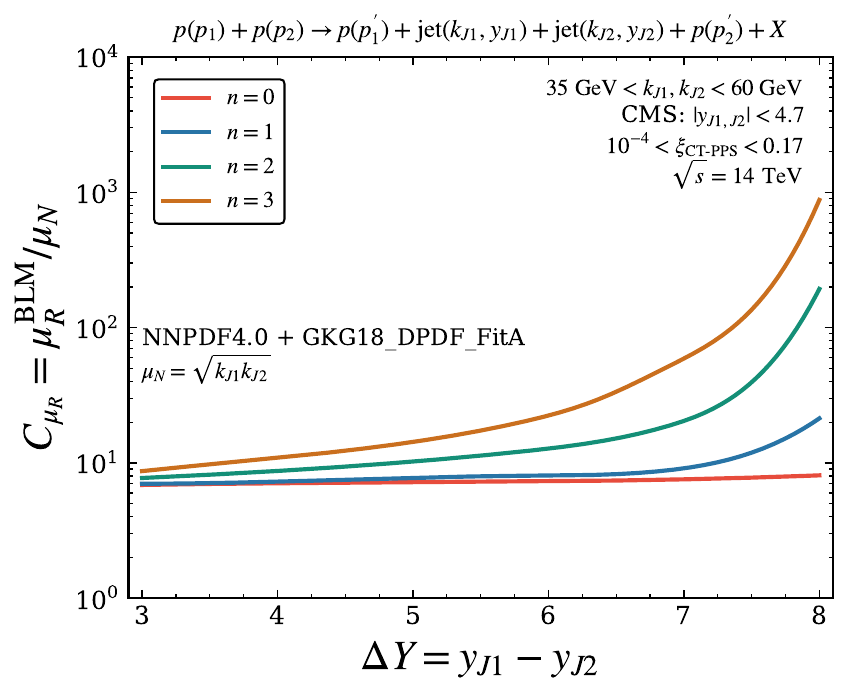}
  \includegraphics[width=0.49\textwidth]{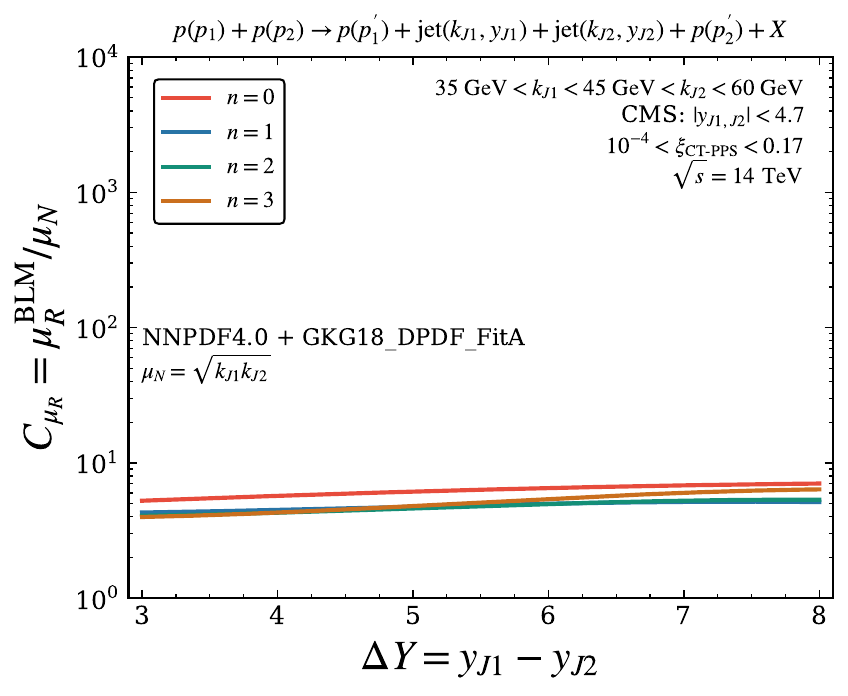}
  
  \caption{ Dependence of the BLM renormalization scales on the final-state rapidity interval $\Delta Y$ for single-diffractive (upper panels) and double-diffractive (lower panels) Mueller--Navelet jet production. The scales are shown for the conformal spins $n=0, 1, 2, 3$ at a center-of-mass energy of $\sqrt{s}=14$ TeV. Results are presented for the symmetric (left panels) and the asymmetric (right panels) CMS transverse-momentum configurations, with the CT-PPS proton acceptance $10^{-4}<\xi<0.17$ and $\mu_N=\sqrt{k_1k_2}$. In all cases, the factorization scales $\mu_{F}$ are set equal to the BLM scale, $\mu^{\text{BLM}}_{R} \equiv C_{\mu_R} \mu_N$.}
  \label{Fig:BLM_scales}
\end{figure}

The BLM scales for the first four azimuthal coefficients, $n=0,1,2,3$, are presented in Fig.~\ref{Fig:BLM_scales} in terms of $C_{\mu_R}=\mu_R^{\rm BLM}/\mu_N$.
As in the inclusive case~\cite{Caporale:2015uva,Celiberto:2020wpk}, the optimal scales are much larger than the natural one.
For the $\varphi$-averaged cross section ($n=0$), we find $C_{\mu_R}\simeq 7$ in the symmetric configuration and $C_{\mu_R}\simeq 5$--$7$ in the asymmetric one. These values are almost independent of $\Delta Y$ and very similar for SD and DD production.
The two configurations differ markedly for the higher harmonics. In the asymmetric configuration, the scales for $n=1,2,3$ lie close to the $n=0$ one and vary smoothly with $\Delta Y$.
In the symmetric configuration, instead, $C_{\mu_R}$ grows rapidly with $n$ and $\Delta Y$. At the upper end of the $\Delta Y$ range, it reaches a few tens (SD) and about $200$ (DD) for $n=2$, and values of order $10^2$ (SD) and almost $10^3$ (DD) for $n=3$.
Such values indicate that, for symmetric cuts, the nonconformal contributions to the higher harmonics depend only weakly on $\mu_R$, so that the BLM condition is satisfied only at very large scales. The stability of the scales in the asymmetric configuration therefore provides further support for the use of disjoint transverse-momentum windows.

\begin{figure}[t]
\centering
  \includegraphics[width=0.49\textwidth]{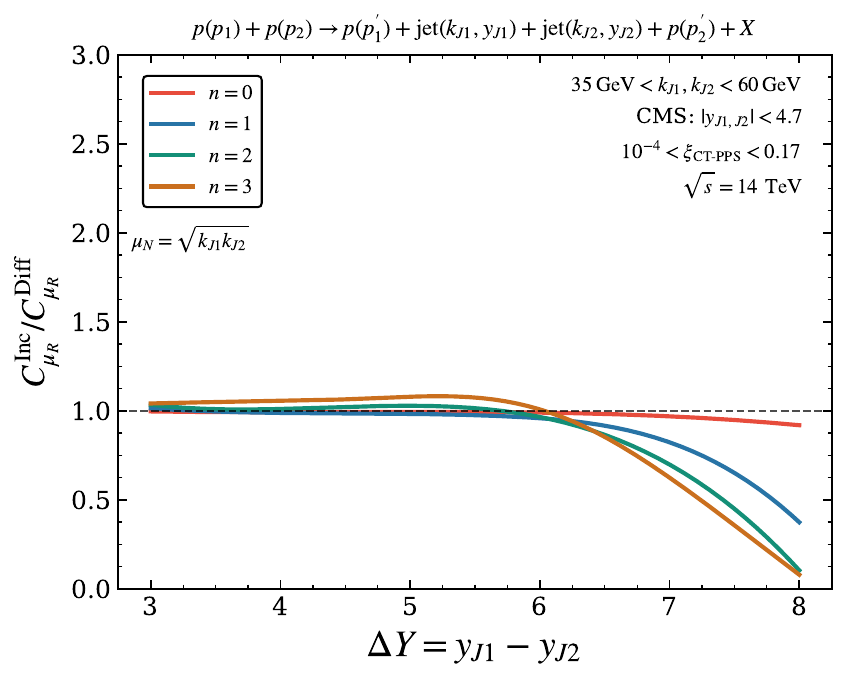}
  \includegraphics[width=0.49\textwidth]{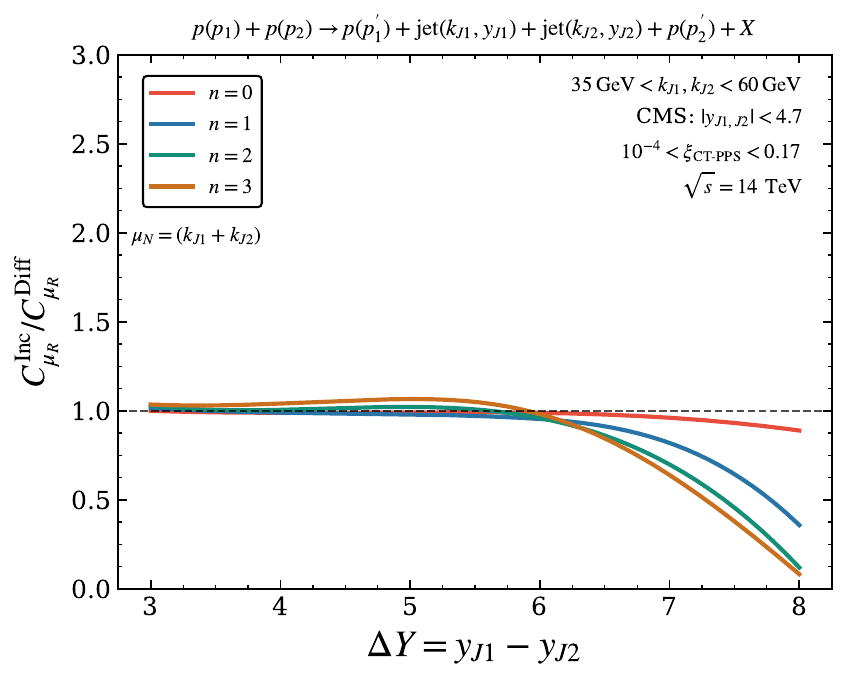}

  \vspace{0.40cm}
  \includegraphics[width=0.49\textwidth]{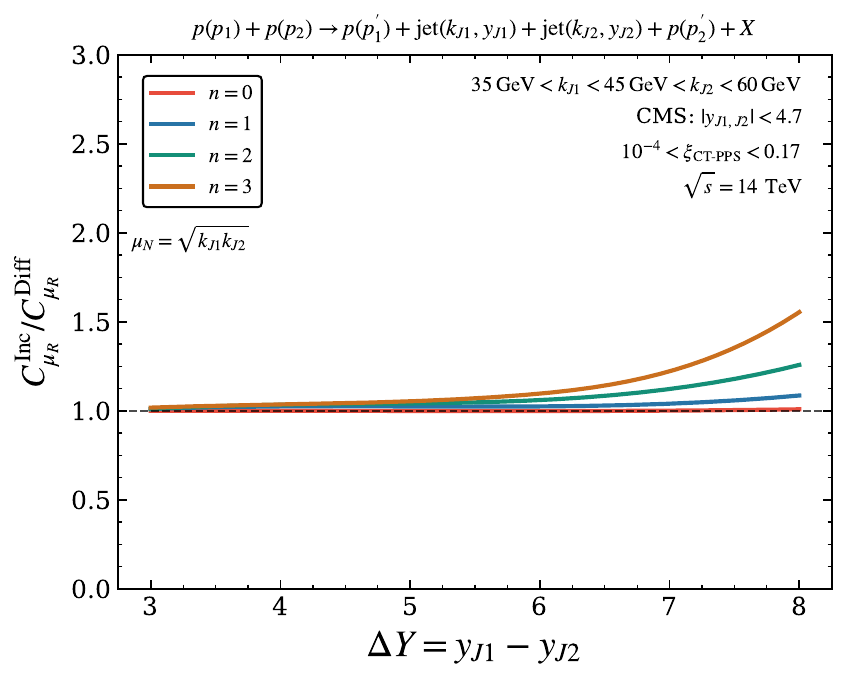}
  \includegraphics[width=0.49\textwidth]{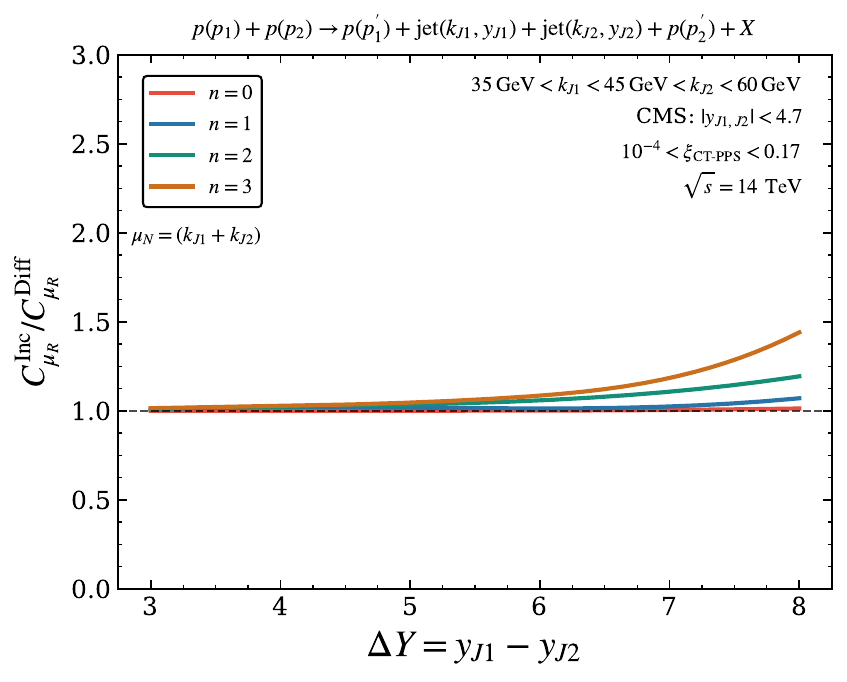} 

  \caption{Ratio of the BLM renormalization scales for inclusive over double-diffractive, $C^{\rm Inc}_{\mu_R}/C^{\rm Diff}_{\mu_R}$, Mueller--Navelet jet production as a function of the rapidity interval $\Delta Y$. Results are shown for the conformal spins $n = 0, 1, 2, 3$ at $\sqrt{s} = 14$ TeV, for the symmetric (upper panels) and asymmetric (lower panels) CMS transverse momentum configurations. The left and right panels correspond to the choices $\mu_N = \sqrt{k_1 k_2}$ and $\mu_N = (k_1 + k_2)$, respectively. }
\label{Fig:BLM_ratio}
\end{figure}

In Fig.~\ref{Fig:BLM_ratio}, we compare the BLM scales for inclusive and DD production.
For $n=0$, the ratio stays close to unity over the whole $\Delta Y$ range; only in the symmetric configuration does it decrease slightly, to $\simeq 0.9$ at $\Delta Y=8$.
For $n\ge 1$, the ratio remains close to unity up to $\Delta Y\simeq 6$. Beyond this point, the diffractive scales become much larger than the inclusive ones in the symmetric configuration (ratio down to $\simeq 0.35$ for $n=1$ and $\simeq 0.1$ for $n=2,3$ at $\Delta Y=8$) and smaller in the asymmetric one (ratio up to $\simeq 1.5$ for $n=3$).
Since the collinear inputs enter the BLM condition only through the LO impact factors (Sec.~\ref{ssec:formalism:scale_opt}), this comparison isolates the effect of replacing the PDFs by DPDFs in both legs. We attribute the deviations at large $\Delta Y$ to the bound $x_J\le\xi_{\max}$, which removes an increasing fraction of the jet phase space as $\Delta Y$ approaches the DD endpoint. The effect is weak for $n=0$ and grows with $n$, being largest in the symmetric configuration, where the BLM condition for the higher harmonics is satisfied only at very large scales and is therefore more sensitive to the weighting of the phase space (Fig.~\ref{Fig:BLM_scales}). The two choices of $\mu_N$ lead to very similar ratios.

\clearpage
%==========================
\subsection{Azimuthally averaged cross sections}
\label{ssec:results:C0}
\begin{figure}[t]
\centering

  \includegraphics[width=0.49\textwidth]{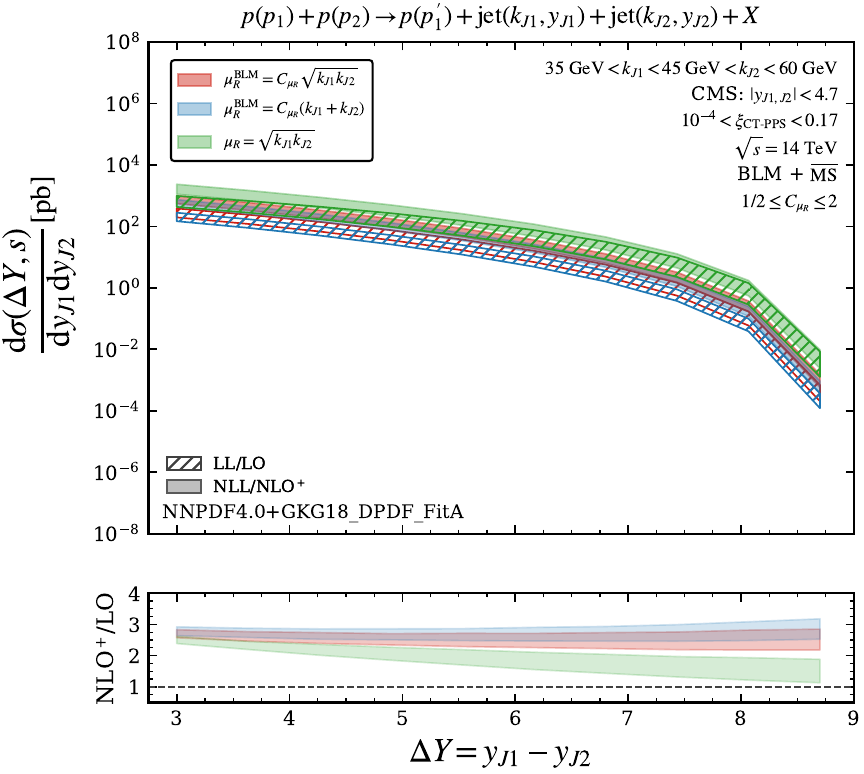}
  \includegraphics[width=0.49\textwidth]{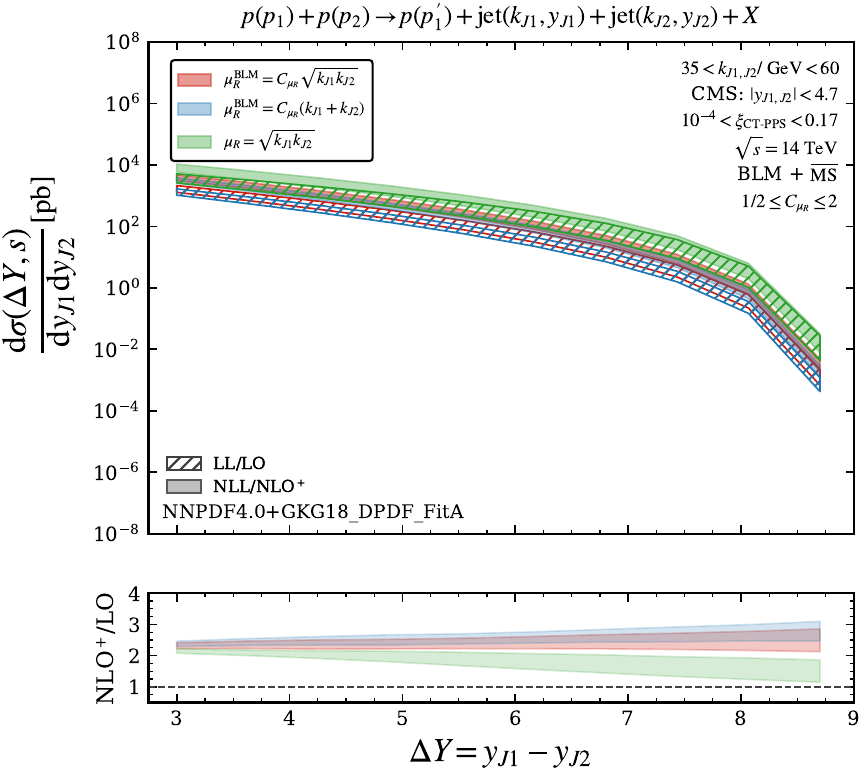}

  \vspace{0.40cm}

  \includegraphics[width=0.49\textwidth]{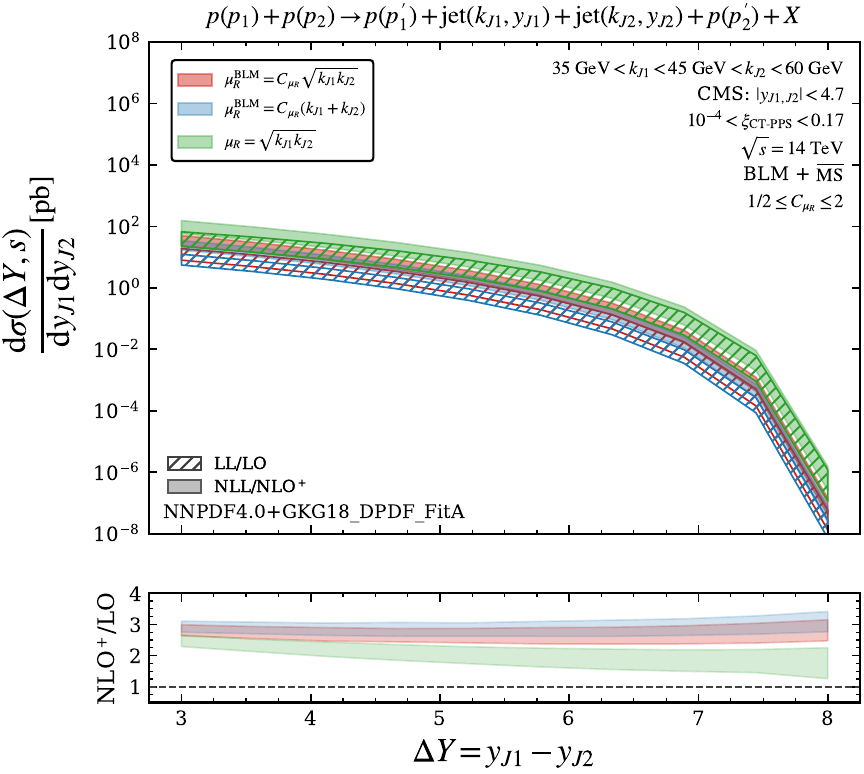}
  \includegraphics[width=0.49\textwidth]{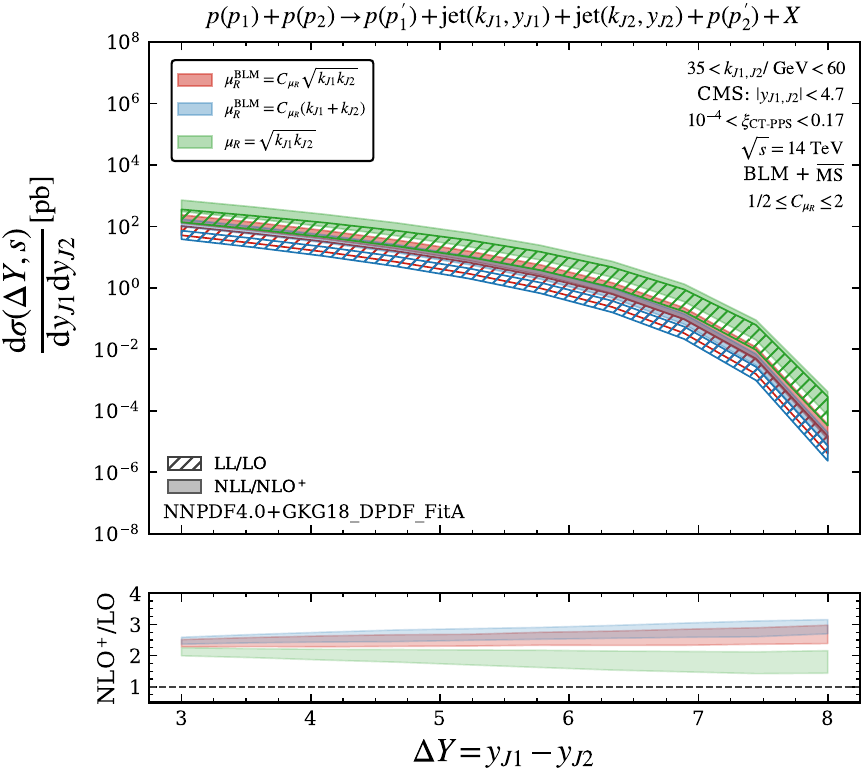}

\caption{Rapidity distribution of the azimuthally averaged cross section for Mueller--Navelet jet production at LL/LO and NLL/NLO$^+$ BFKL accuracy for $\sqrt{s}=14$ TeV. The upper panels correspond to single-diffractive production, while the lower panels show the double-diffractive case. The left (right) panels correspond to the asymmetric (symmetric) CMS configuration. Red and blue bands refer to the BLM scales with $\mu_N=\sqrt{k_1k_2}$ and $\mu_N=k_1+k_2$, respectively, and green bands to the natural scale $\mu_R=\sqrt{k_1k_2}$; bands correspond to $1/2\le C_\mu\le 2$ and include the Monte Carlo integration uncertainty. The bottom subpanels display the ratio between the NLL/NLO$^+$ and LL/LO results. The variable $\xi_{\text{CT-PPS}}$ denotes the proton fractional momentum loss measured in the CT-PPS Roman Pot detectors}
\label{Fig:C0_DY}
\end{figure}

%==========================
The $\Delta Y$-distribution of the $\varphi$-averaged cross section, $C_0=d\sigma/d\Delta Y$, is shown in Fig.~\ref{Fig:C0_DY}. It includes the gap survival factors $S^2=0.06$ (SD) and $0.02$ (DD).
In the symmetric configuration, the NLL/NLO$^+$ predictions with BLM scales at $\Delta Y=3$ are of order $10^3$~pb for SD production and $10^2$~pb for DD production. In the asymmetric configuration, they are a few times smaller.
The cross sections fall steeply with $\Delta Y$. Up to $\Delta Y=8$, they decrease by three to four orders of magnitude for SD production and seven for DD production.
Besides the large-$x$ suppression of the parton densities, the phase space shrinks because of the bound $x_J\le\xi_{\max}$. This bound acts on both jets in the DD case, which explains the stronger suppression of DD production at large $\Delta Y$.

The lower panels of Fig.~\ref{Fig:C0_DY} show that the higher-order corrections to $C_0$ are large.
With BLM scales, the NLL/NLO$^+$ to LL/LO ratio is $\simeq 2$--$3$ and approximately constant over the whole $\Delta Y$ range, for both SD and DD production and for both configurations. The higher-order corrections thus leave the $\Delta Y$-shape of the LL/LO prediction almost unchanged and enhance its normalization.
This enhancement comes from the non-exponentiated part of the NLL/NLO$^+$ expression: predominantly the NLO corrections to the jet impact factors and, to a lesser extent, the positive term generated by the scheme transformation, proportional to $T^{\rm conf}$ in the MOM scheme and to $-T^{\beta}$ in the $\overline{\rm MS}$ one (Sec.~\ref{ssec:formalism:scale_opt}).
With the natural scale, the ratio decreases from $\simeq 2.3$ at $\Delta Y=3$ to $\simeq 1.5$ at the largest $\Delta Y$. This trend is mainly driven by the negative NLL corrections to the BFKL kernel, which grow with the rapidity interval~\cite{Caporale:2014gpa,Celiberto:2020wpk}, while the relative weight of the NLO impact-factor corrections also decreases with $\Delta Y$ at this scale.
The three scale choices give predictions that differ by more than their individual bands. The natural-scale predictions are the largest, since the natural scale is much lower than the BLM ones and thus corresponds to a larger coupling, while the bands of the two BLM variants overlap.
This spread, a factor of about $2$--$3$, should be regarded as the perturbative uncertainty on the absolute normalization.

\begin{figure}[t]
\centering

  \includegraphics[width=0.49\textwidth]{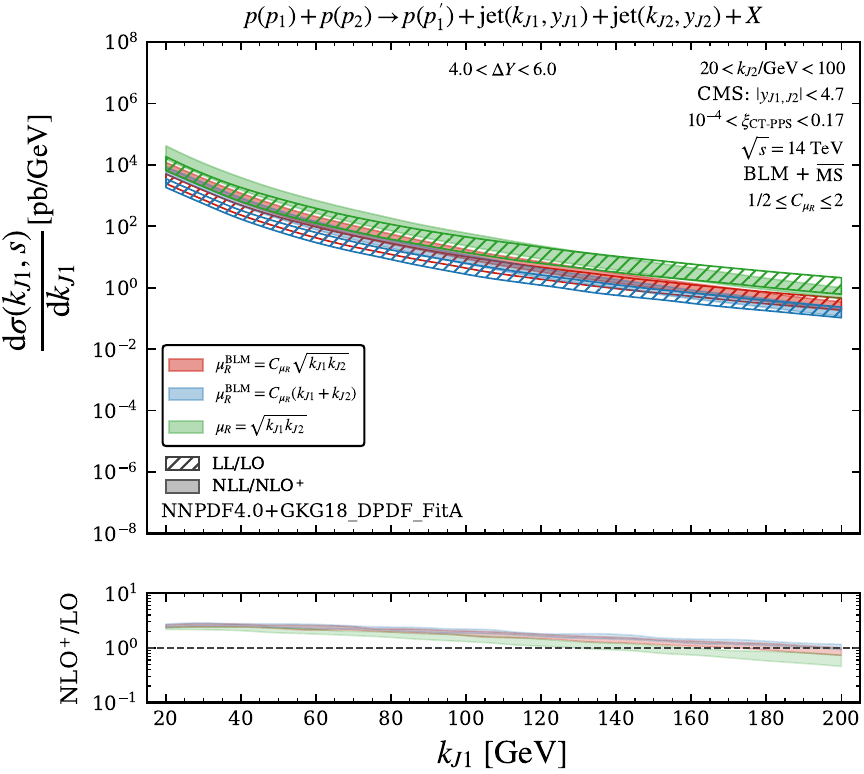}
  \includegraphics[width=0.49\textwidth]{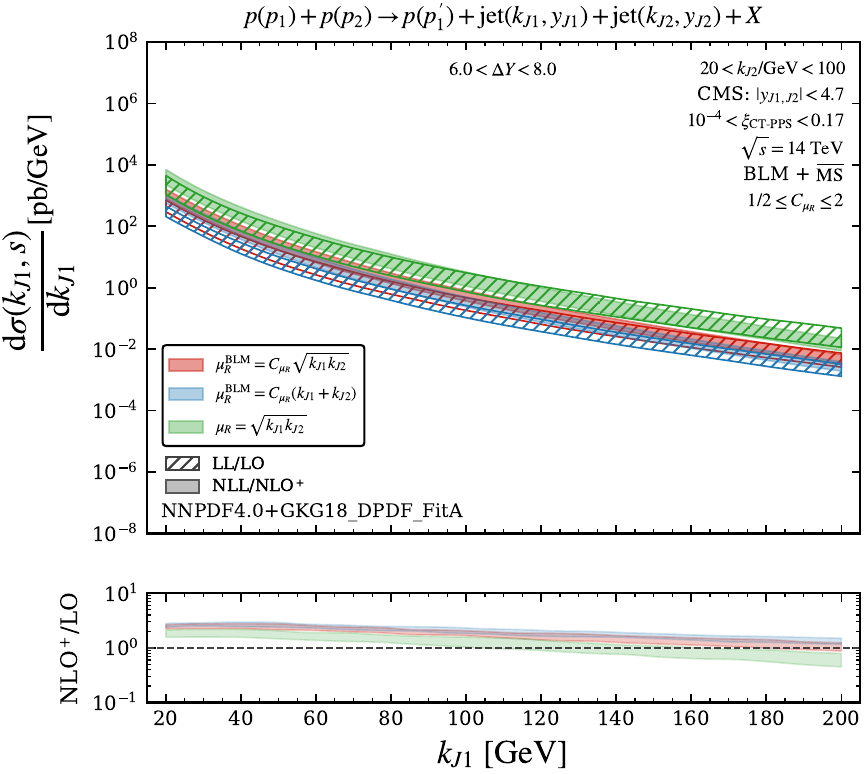}

  \vspace{0.40cm}

  \includegraphics[width=0.49\textwidth]{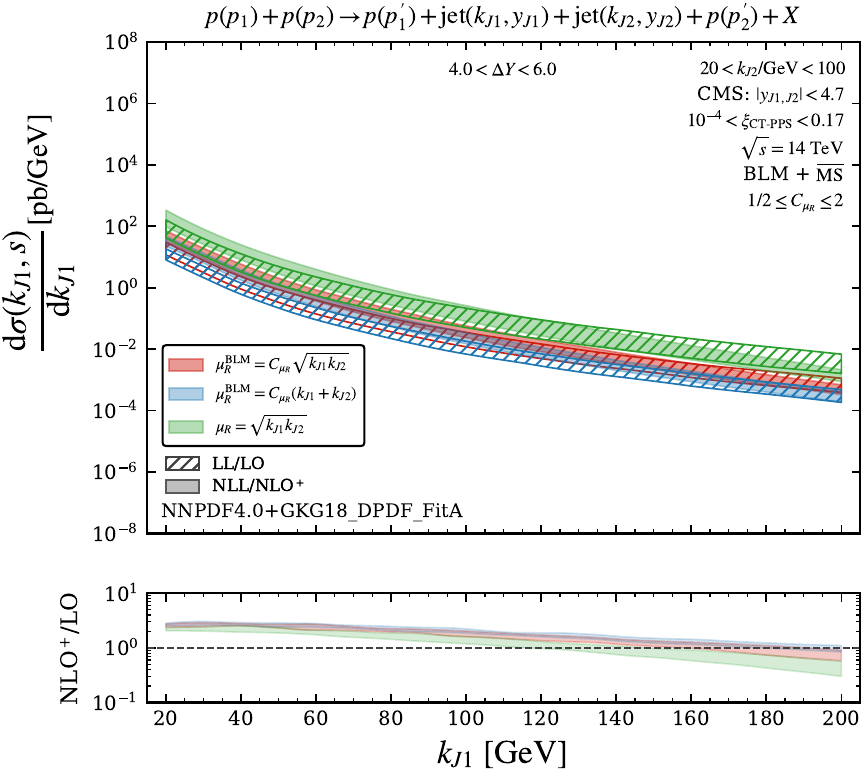}
  \includegraphics[width=0.49\textwidth]{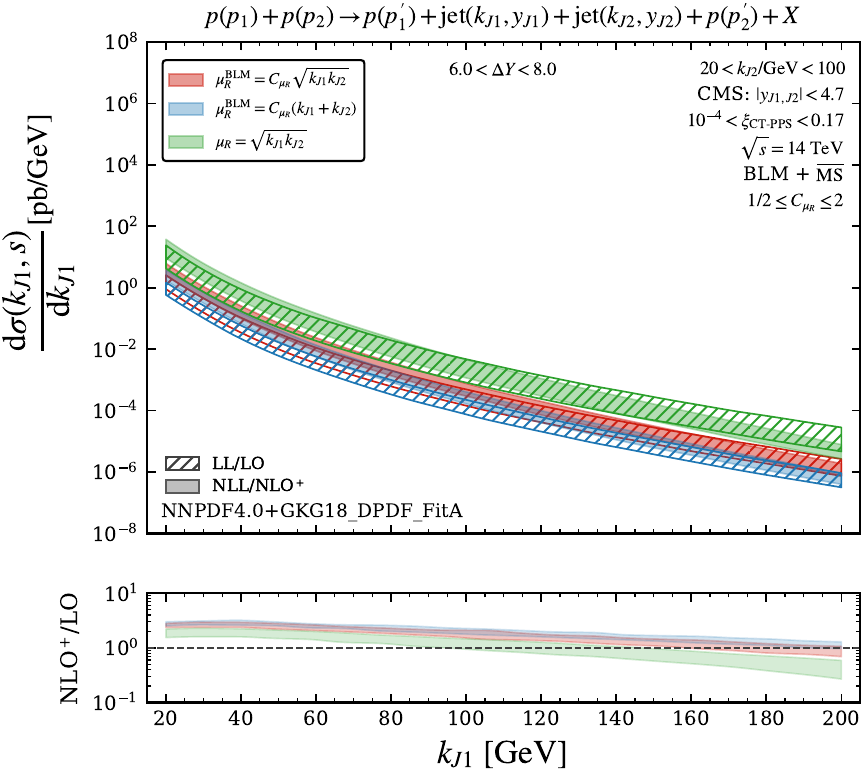}

  \caption{Transverse momentum distribution of the azimuthally averaged cross section for Mueller--Navelet jet production at LL/LO and NLL/NLO$^+$ BFKL accuracy for $\sqrt{s}=14$ TeV. The upper panels correspond to single-diffractive production, while the lower panels show the double-diffractive case. The left (right) panels correspond to the rapidity-interval bin $4<\Delta Y<6$ ($6<\Delta Y<8$), with $20~\mathrm{GeV}<k_{2}<100~\mathrm{GeV}$. The bottom subpanels display the ratio between the NLL/NLO$^+$ and LL/LO results.}
\label{Fig:C0_kt}
\end{figure}

The transverse-momentum distribution of the jet emitted from the diffractive side is shown in Fig.~\ref{Fig:C0_kt} for $20~\mathrm{GeV}<k_2<100~\mathrm{GeV}$ and two rapidity bins, $4<\Delta Y<6$ and $6<\Delta Y<8$.
The distributions fall by four to six orders of magnitude between $k_1=20$ and $200$~GeV, more steeply for DD production and in the larger-$\Delta Y$ bin.
At fixed rapidity, larger transverse momenta correspond to larger longitudinal fractions, so the bound $x_J\le\xi_{\max}$ reduces the accessible phase space as $k_1$ increases.
The NLL/NLO$^+$ to LL/LO ratio is $\simeq 2.5$ at small $k_1$. For BLM scales it decreases toward unity at $k_1\simeq 200$~GeV, while for the natural scale it falls below one.
For $k_1\gtrsim 100$~GeV, above the upper limit of the $k_2$ range, the jet on the diffractive side is always harder than the other one, and $k_1/k_2$ reaches $10$ at the end of the spectrum ($k_1=200$~GeV, $k_2=20$~GeV).
In this region, besides the energy logarithms resummed by BFKL, large logarithms of $k_1^2/k_2^2$ arise from emissions ordered in transverse momentum. These logarithms enter the NLL kernel and the NLO impact factors only through the first terms of their perturbative expansion, and they are responsible for the instability of the NLL BFKL kernel in the collinear region~\cite{Salam:1998tj}.
The decrease of the NLL/NLO$^+$ to LL/LO ratio at large $k_1$ is consistent with the growing weight of these contributions, and the predictions in this region should be interpreted with care.

%\clearpage
%==========================
\subsection{Azimuthal correlations and their ratios}
\label{ssec:results:Rnm}
\begin{figure}[t]
\centering

  \includegraphics[width=0.43\textwidth]{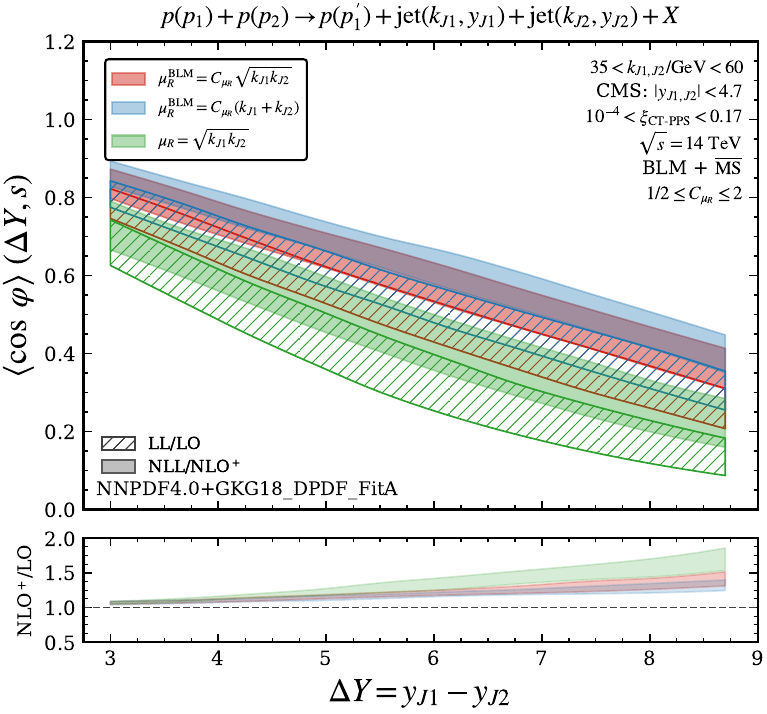}
  \includegraphics[width=0.43\textwidth]{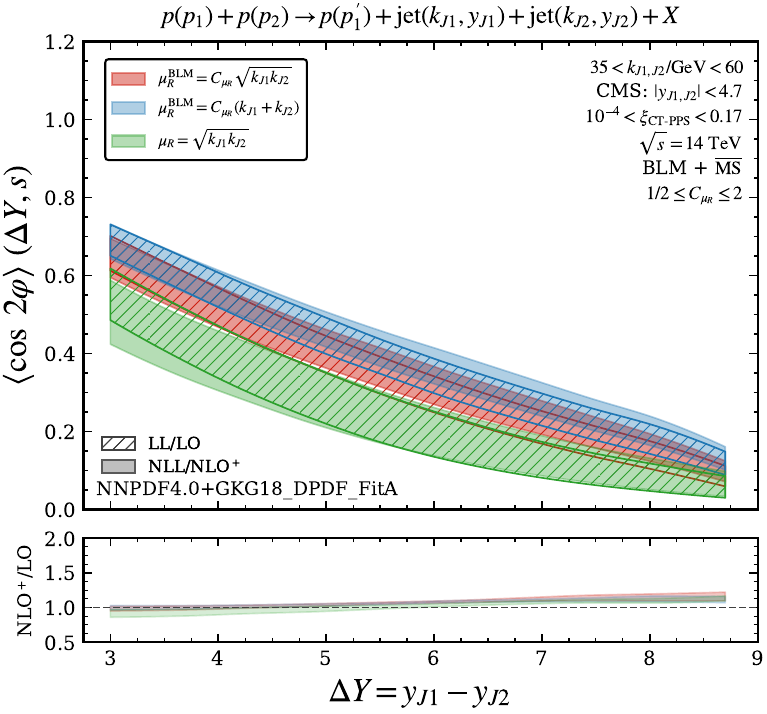}

  \vspace{0.40cm}

  \includegraphics[width=0.43\textwidth]{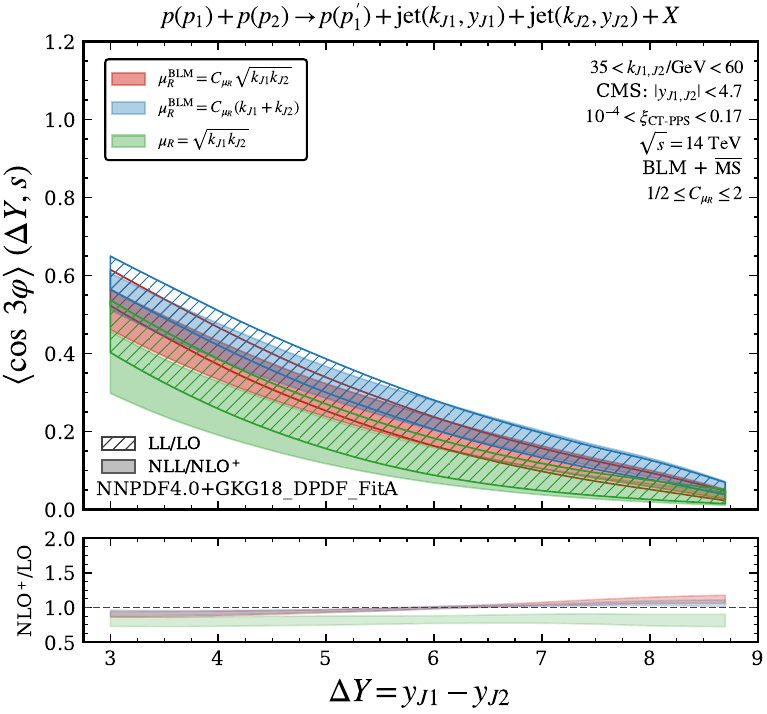}
  \includegraphics[width=0.43\textwidth]{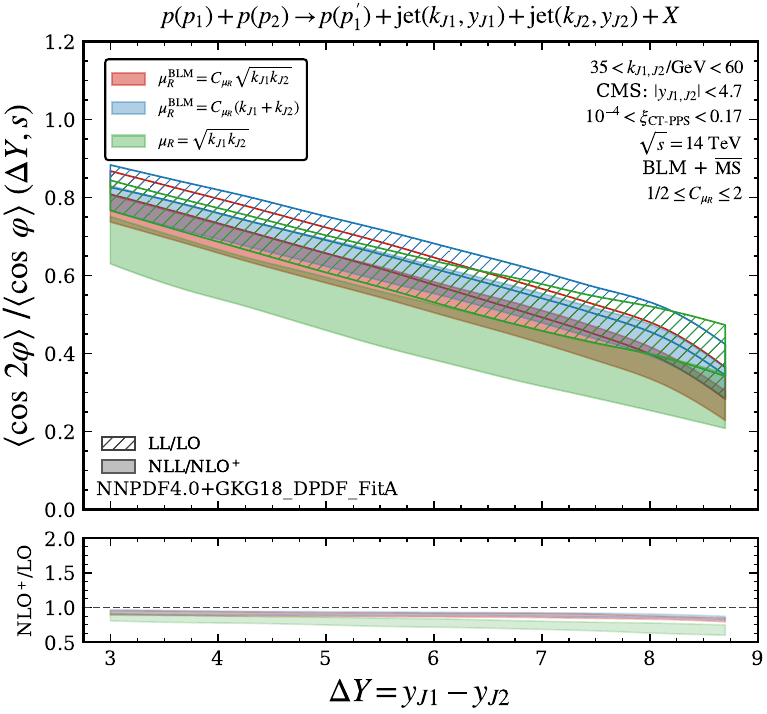}

  \vspace{0.40cm}

  \includegraphics[width=0.43\textwidth]{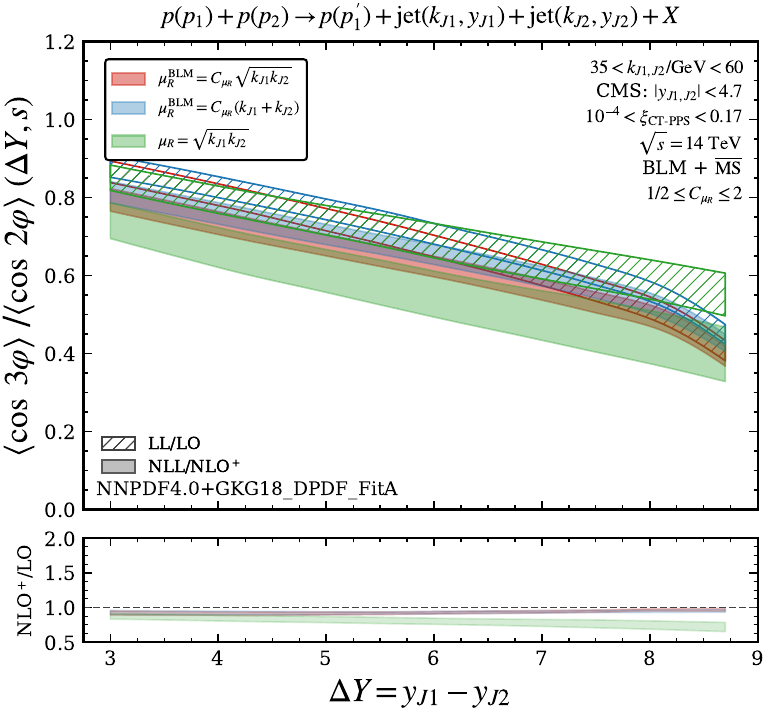}

\caption{Azimuthal correlations for single-diffractive Mueller--Navelet jet production as a function of the rapidity separation $\Delta Y$ at LL/LO and NLL/NLO$^+$ BFKL accuracy for $\sqrt{s}=14$ TeV in the symmetric transverse-momentum configuration of the tagged jets. The observables shown are $\langle \cos(n\varphi) \rangle$ and their ratios. The bottom subpanels display the ratio between the NLL/NLO$^+$ and LL/LO results.}
\label{Fig:Rnm_SD_sym}
\end{figure}

\begin{figure}[t]
\centering

  \includegraphics[width=0.43\textwidth]{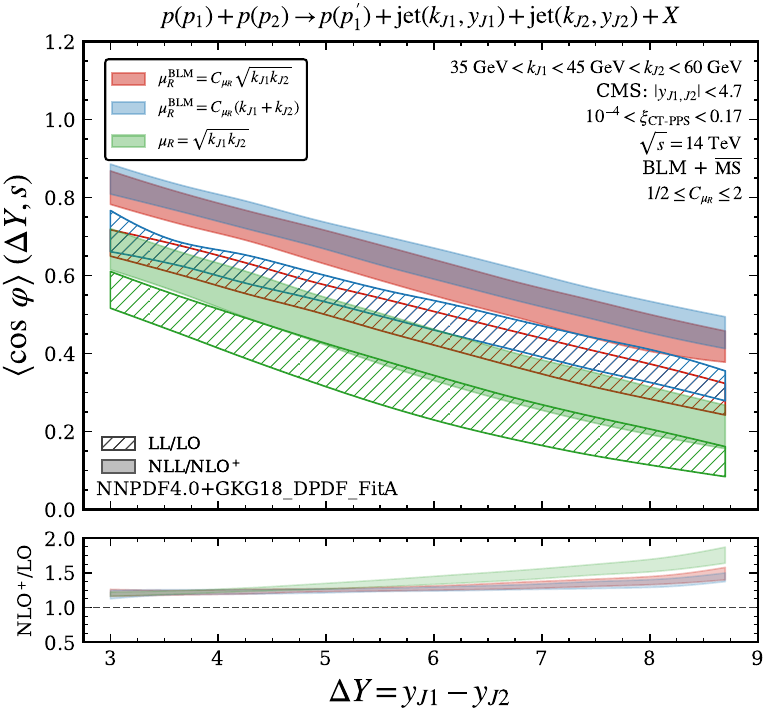}
  \includegraphics[width=0.43\textwidth]{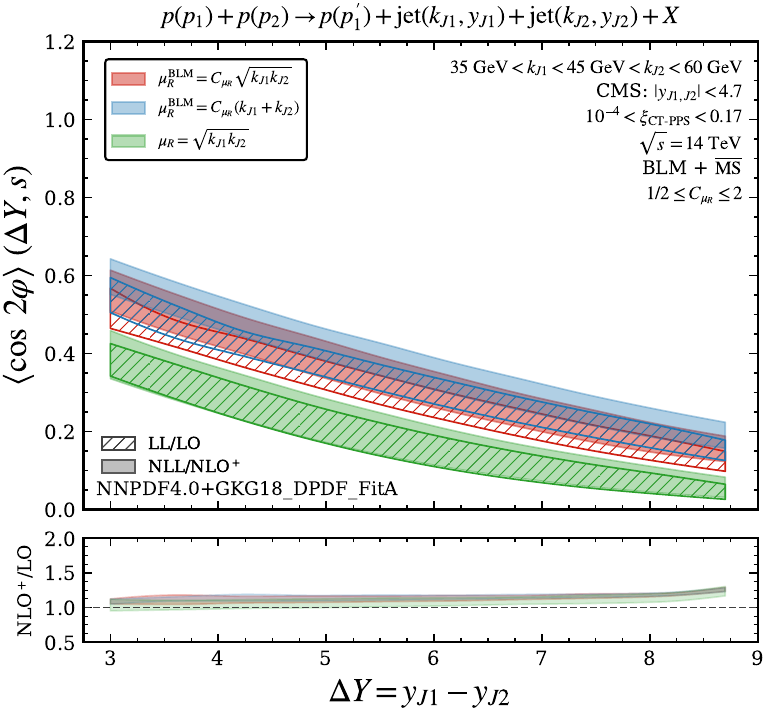}

  \vspace{0.40cm}

  \includegraphics[width=0.43\textwidth]{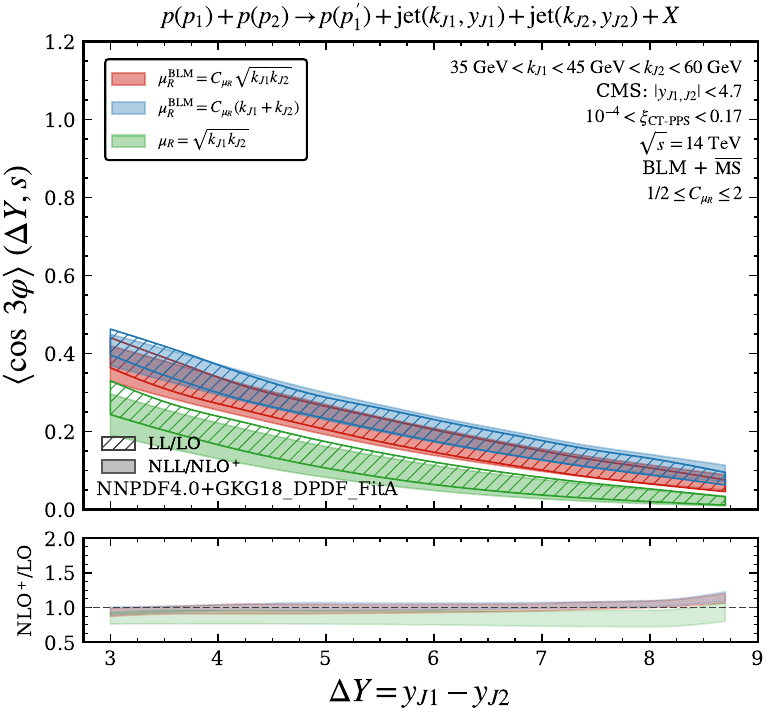}
  \includegraphics[width=0.43\textwidth]{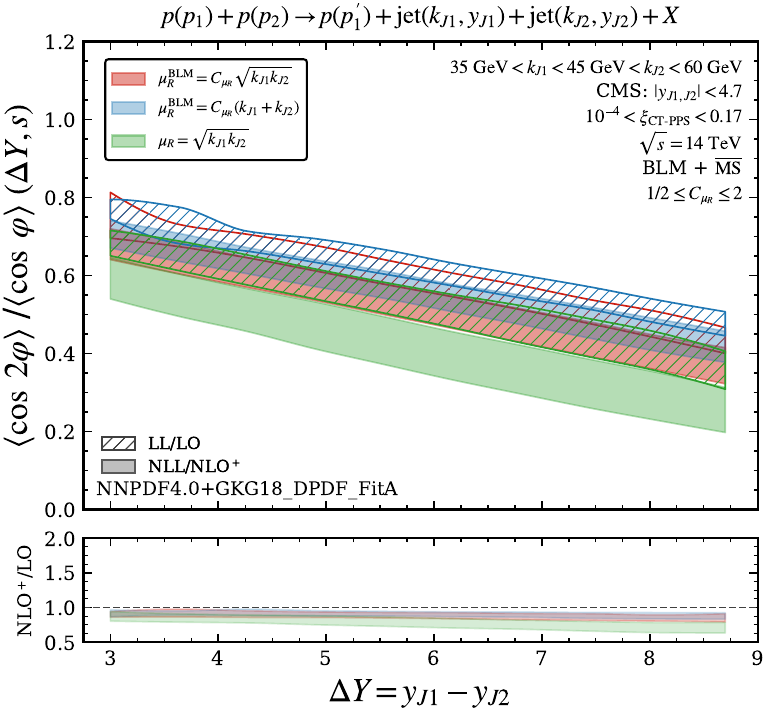}

  \includegraphics[width=0.43\textwidth]{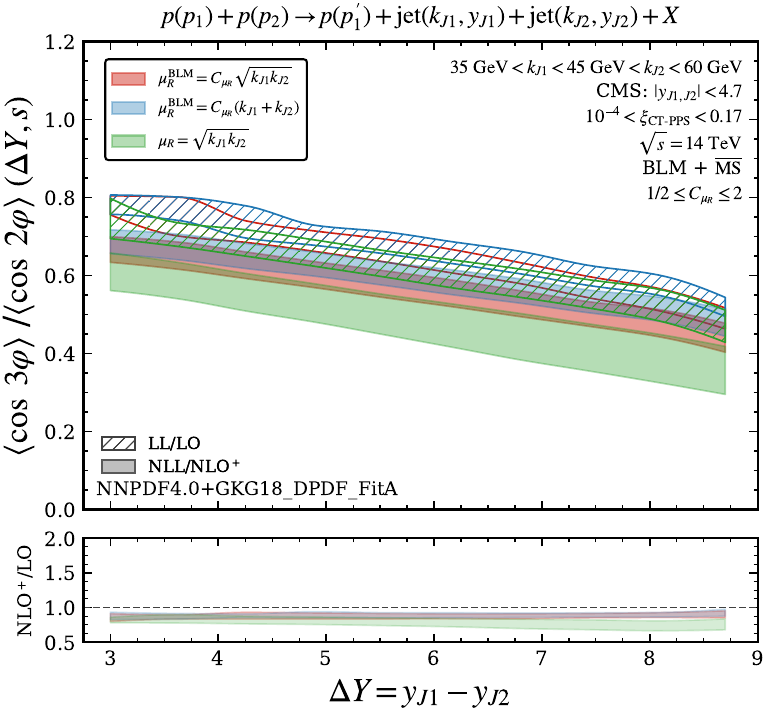}

\caption{Azimuthal correlations for single-diffractive Mueller--Navelet jet production as a function of the rapidity separation $\Delta Y$ at LL/LO and NLL/NLO$^+$ BFKL accuracy for $\sqrt{s}=14$ TeV in the asymmetric transverse-momentum configuration of the tagged jets. The observables shown are $\langle \cos(n\varphi) \rangle$ and their ratios. The bottom subpanels display the ratio between the NLL/NLO$^+$ and LL/LO results.}
\label{Fig:Rnm_SD_asym}
\end{figure}

\begin{figure}[t]
\centering

  \includegraphics[width=0.43\textwidth]{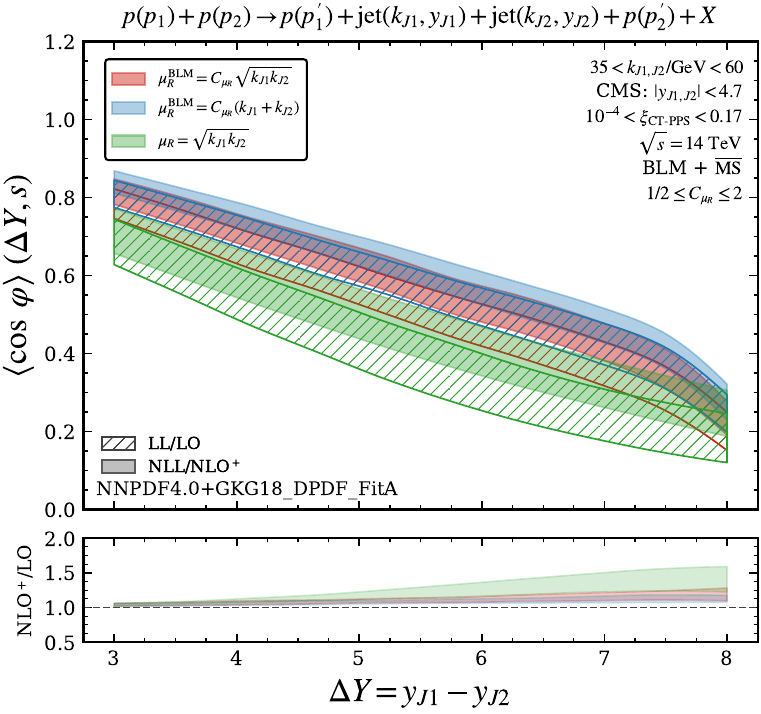}
  \includegraphics[width=0.43\textwidth]{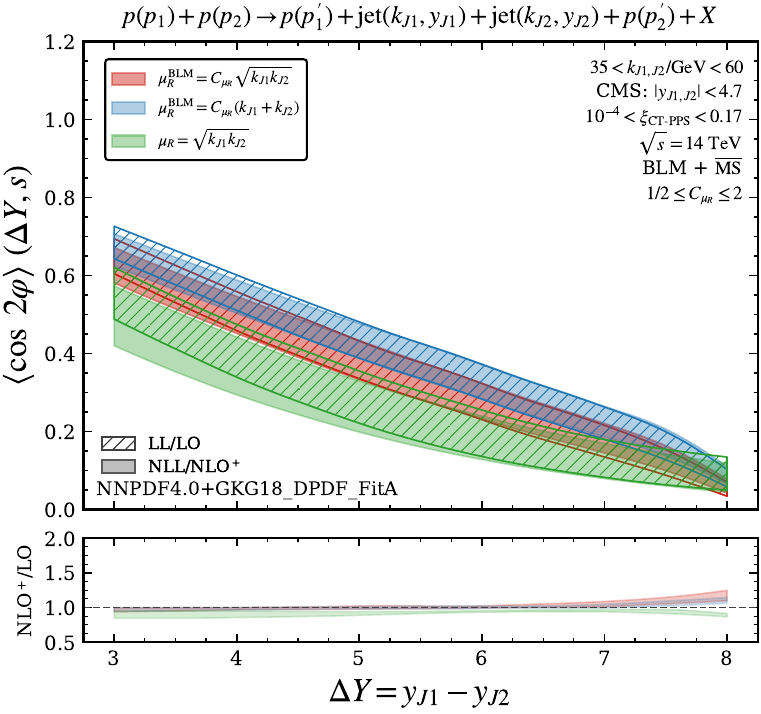}

  \vspace{0.40cm}

  \includegraphics[width=0.43\textwidth]{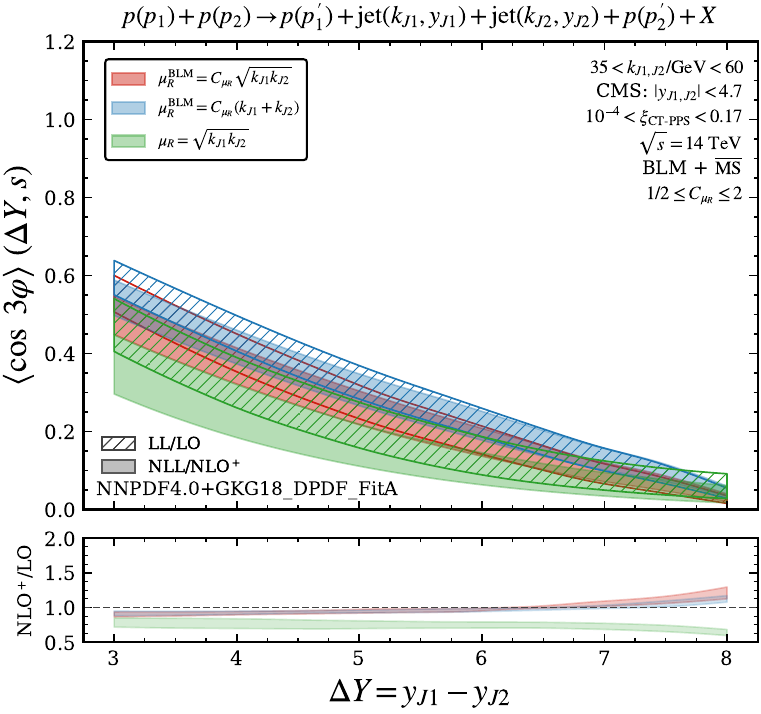}
  \includegraphics[width=0.43\textwidth]{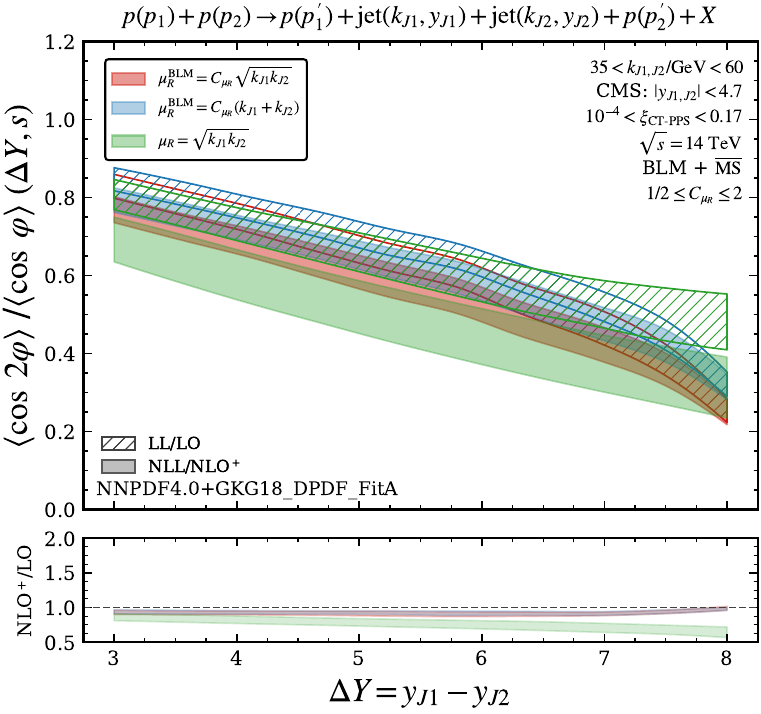}

  \vspace{0.40cm}

  \includegraphics[width=0.43\textwidth]{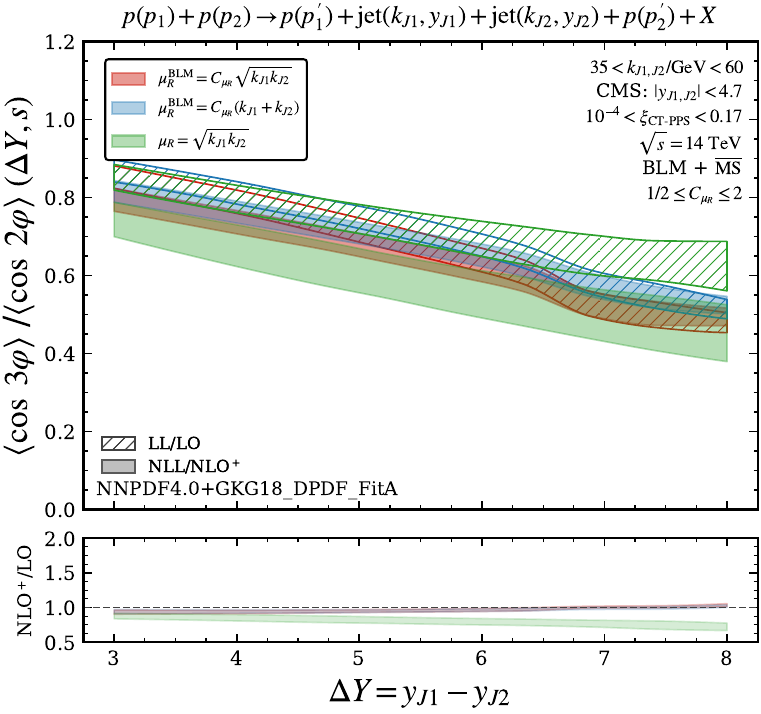}

\caption{Azimuthal correlations for double-diffractive Mueller--Navelet jet production as a function of the rapidity separation $\Delta Y$ at LL/LO and NLL/NLO$^+$ BFKL accuracy for $\sqrt{s}=14$ TeV in the symmetric transverse-momentum configuration of the tagged jets. The observables shown are $\langle \cos(n\varphi) \rangle$ and their ratios. The bottom subpanels display the ratio between the NLL/NLO$^+$ and LL/LO results.}
\label{Fig:Rnm_DD_sym}
\end{figure}

\begin{figure}[t]
\centering

  \includegraphics[width=0.43\textwidth]{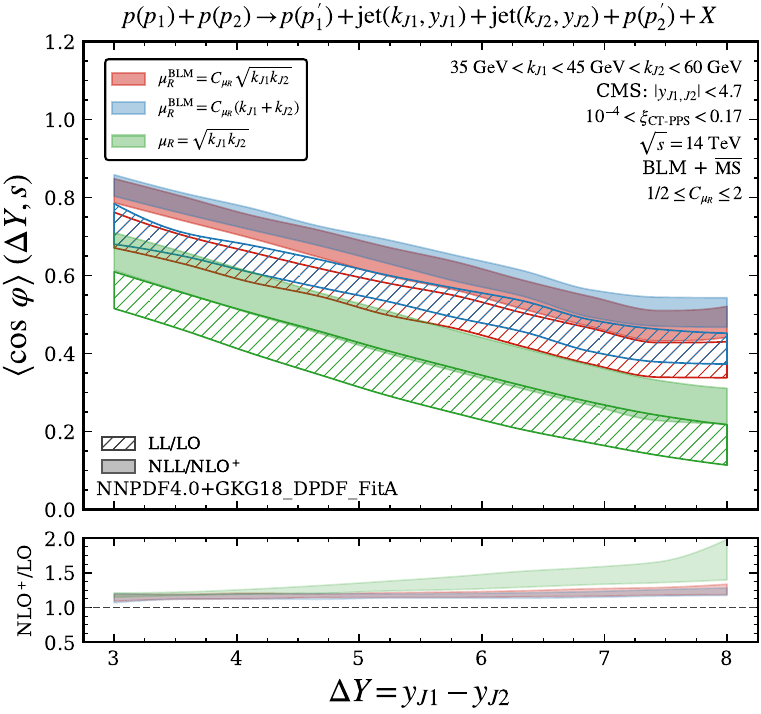}
  \includegraphics[width=0.43\textwidth]{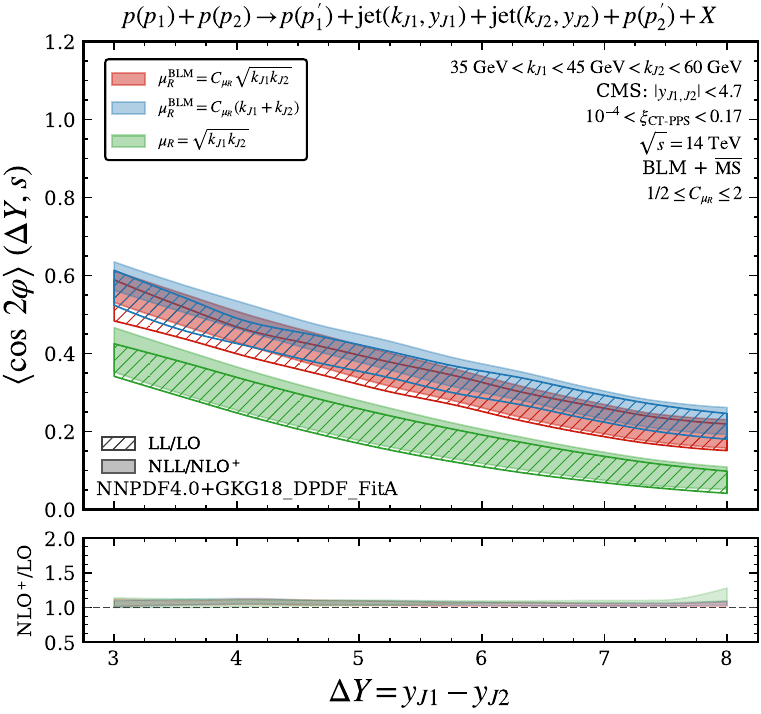}

  \vspace{0.40cm}

  \includegraphics[width=0.43\textwidth]{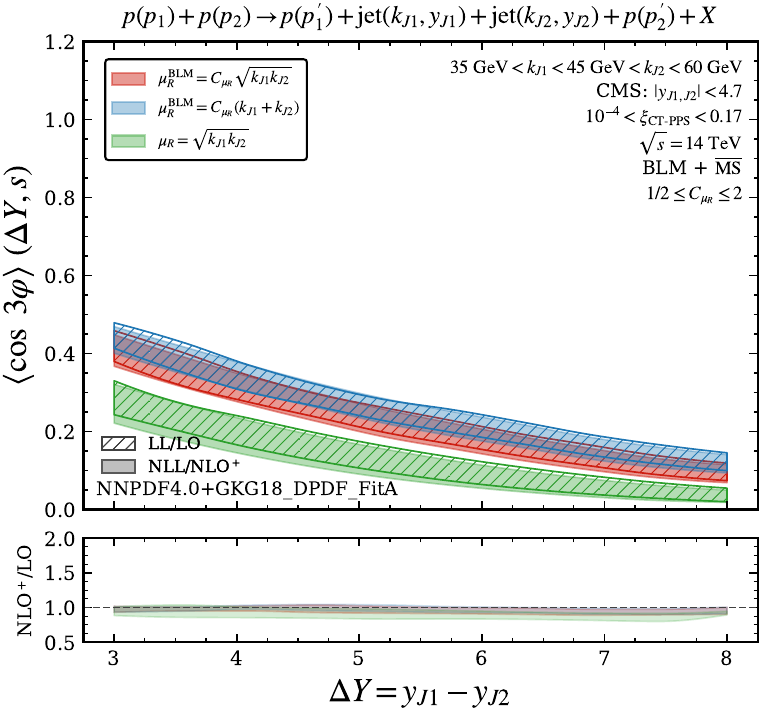}
  \includegraphics[width=0.43\textwidth]{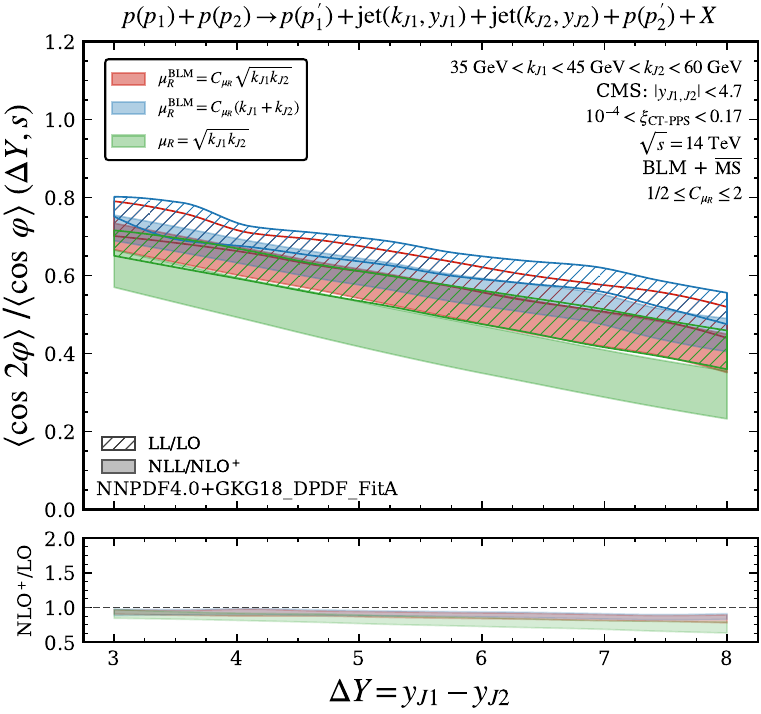}

  \vspace{0.40cm}

  \includegraphics[width=0.43\textwidth]{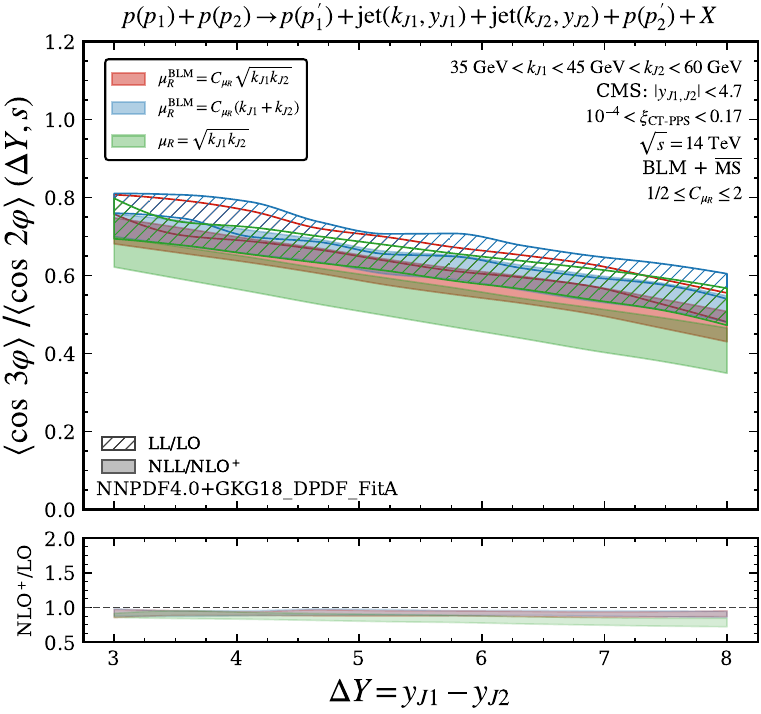}

\caption{Azimuthal correlations for double-diffractive Mueller--Navelet jet production as a function of the rapidity separation $\Delta Y$ at LL/LO and NLL/NLO$^+$ BFKL accuracy for $\sqrt{s}=14$ TeV in the asymmetric transverse-momentum configuration of the tagged jets. The observables shown are $\langle \cos(n\varphi) \rangle$ and their ratios. The bottom subpanels display the ratio between the NLL/NLO$^+$ and LL/LO results.}
\label{Fig:Rnm_DD_asym}
\end{figure}

%==========================
The azimuthal correlations $R_{n0}\equiv\langle\cos(n\varphi)\rangle=C_n/C_0$, for $n=1,2,3$, and the ratios $R_{21}=C_2/C_1$ and $R_{32}=C_3/C_2$ are shown in Figs.~\ref{Fig:Rnm_SD_sym}--\ref{Fig:Rnm_DD_asym}.
All correlations decrease monotonically with $\Delta Y$ and follow the hierarchy $R_{10}>R_{20}>R_{30}$. In the symmetric SD case with BLM scales, between $\Delta Y=3$ and $\Delta Y\simeq 8.7$, $R_{10}$ decreases from $\simeq 0.8$ to $\simeq 0.3$--$0.4$, $R_{20}$ from $\simeq 0.65$ to $\simeq 0.1$, and $R_{30}$ from $\simeq 0.55$ to $\simeq 0.05$.
The NLL/NLO$^+$ corrections increase $R_{10}$, by up to $\simeq 40\%$ with BLM scales and $\simeq 80\%$ with the natural scale at large $\Delta Y$. The LL/LO approximation therefore overestimates the decorrelation, in agreement with the inclusive case, where NLL corrections were found to be essential to describe the CMS data~\cite{Ducloue:2013bva,Caporale:2014gpa,Celiberto:2020wpk}.
With BLM scales, the NLL/LL ratio for $R_{20}$ and $R_{30}$ stays within $10$--$20\%$ of unity.
The ratios $R_{21}$ and $R_{32}$ are the most stable observables. With BLM scales, their NLL/LL ratio is $\simeq 0.85$--$0.95$, essentially independent of $\Delta Y$, and the two BLM variants overlap; with the natural scale, it decreases with $\Delta Y$ down to $\simeq 0.6$--$0.7$.
Since these ratios do not involve $C_0$, which receives the largest higher-order corrections, they are expected to provide a cleaner probe of the BFKL dynamics~\cite{SabioVera:2006cza,SabioVera:2007ndx}.
For all observables, BLM optimization reduces the scale sensitivity compared with the natural scale, whose bands are the widest.

The asymmetric configuration (Fig.~\ref{Fig:Rnm_SD_asym}) shows two notable differences.
First, the higher harmonics are reduced at small $\Delta Y$. For instance, $R_{30}\simeq 0.4$ instead of $\simeq 0.55$ at $\Delta Y=3$, reflecting the suppression of exactly back-to-back configurations when $k_1\ne k_2$.
Second, the NLL effect on $R_{10}$ is already visible at $\Delta Y=3$ (ratio $\simeq 1.2$), consistent with the enhanced weight of the radiative contributions once the Born configuration is excluded~\cite{Celiberto:2015yba}.
Together with the smooth, $n$-independent BLM scales of Fig.~\ref{Fig:BLM_scales}, this makes the asymmetric configuration the more stable setup for a quantitative comparison with data.

The DD correlations are shown in Figs.~\ref{Fig:Rnm_DD_sym} and \ref{Fig:Rnm_DD_asym}. Up to $\Delta Y\simeq 7$, they agree with the SD ones within the scale uncertainty bands.
The normalized observables are therefore largely insensitive to the diffractive nature of the process: at LO, the DPDFs enter the impact factors only through $f^D_{\rm eff}(x_J)$, so in the ratios they act only as a reweighting of the jet phase space, while a constant $S^2$ cancels.
Visible differences appear only close to the DD kinematic endpoint. For $\Delta Y\gtrsim 7.5$, $R_{10}$ and $R_{21}$ fall more steeply in the symmetric configuration, while $R_{10}$ flattens in the asymmetric one. This is the region where the BLM scales for $n\ge1$ depart most strongly from the inclusive ones (Fig.~\ref{Fig:BLM_ratio}). A direct comparison with inclusive Mueller--Navelet production in the same kinematics and with the same scale setting supports this picture. In the symmetric configuration, $R_{10}$ for SD and DD production differs from the inclusive one by less than $5\%$ up to $\Delta Y\simeq 6.5$, while the higher ratios are lower by up to $\simeq 25\%$; at $\Delta Y\simeq 8$, the DD values of $R_{10}$, $R_{21}$ and $R_{20}$ are lower than the inclusive ones by factors of about $1.6$, $2$ and $3$, respectively. In the asymmetric configuration, the diffractive ratios are slightly larger than the inclusive ones at small $\Delta Y$, by $\simeq 5$--$10\%$, and coincide with them within the scale bands for $\Delta Y\gtrsim 6$.


\clearpage
%==========================
\subsection{Azimuthal distributions}
\label{ssec:results:phi}
\begin{figure}[t]
\centering

  \includegraphics[width=0.49\textwidth]{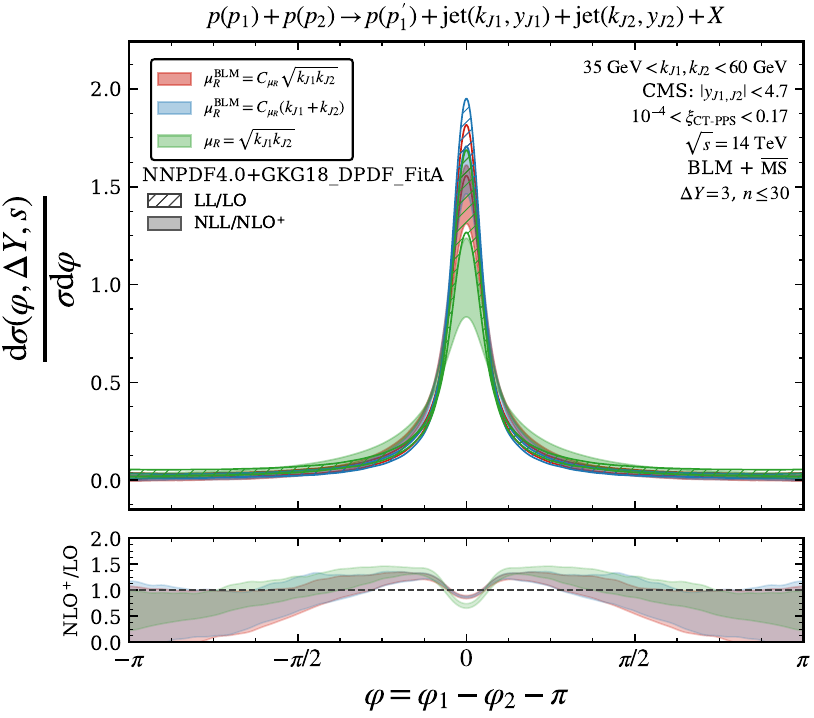}
  \includegraphics[width=0.49\textwidth]{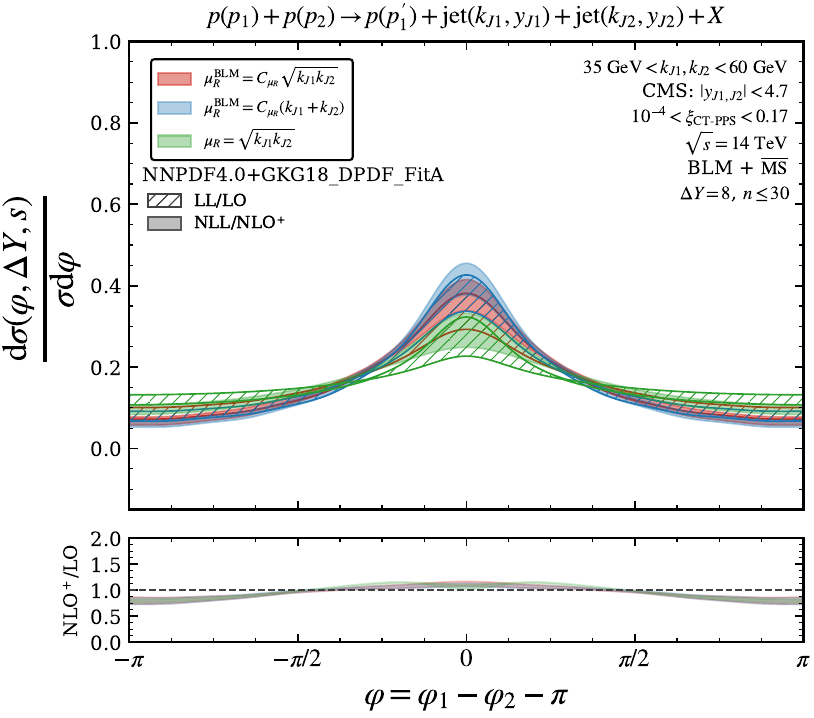}

  \vspace{0.40cm}

  \includegraphics[width=0.49\textwidth]{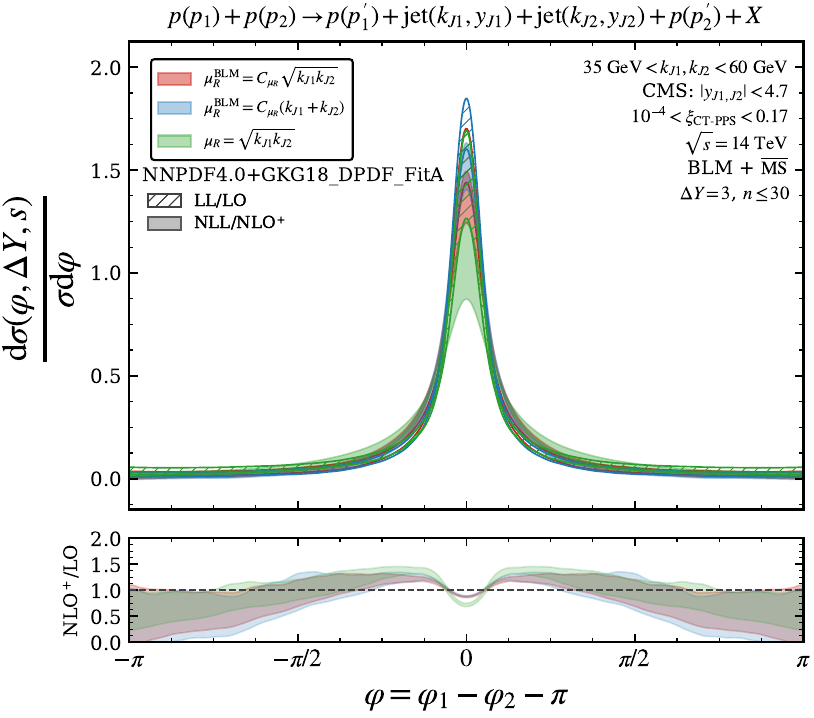}
  \includegraphics[width=0.49\textwidth]{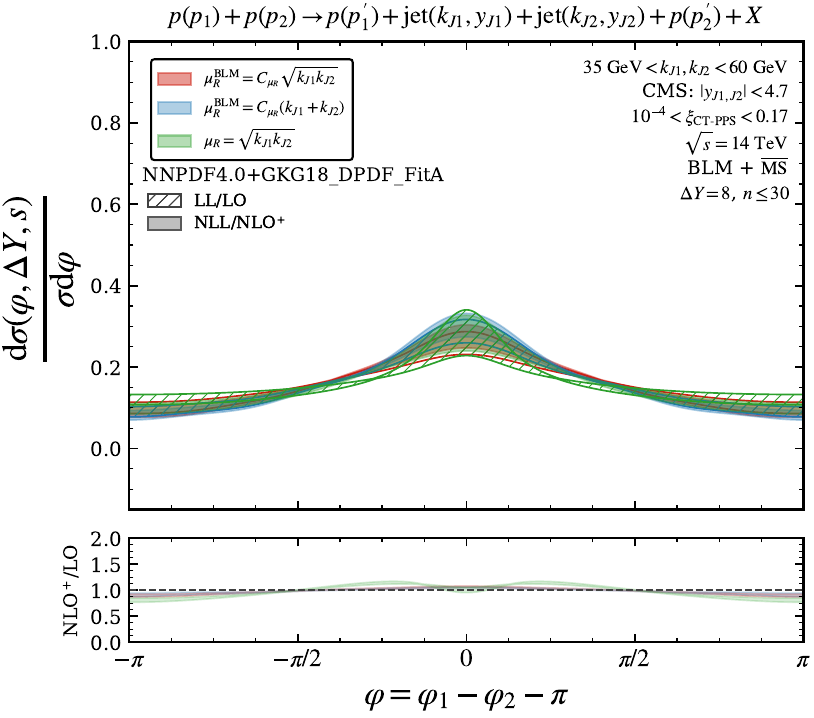}

\caption{Normalized azimuthal distribution for single-diffractive (upper panels) and double-diffractive (lower panels) Mueller--Navelet jet production at LL/LO and NLL/NLO$^+$ BFKL accuracy for $\sqrt{s}=14$~TeV. The left (right) panels correspond to a rapidity interval of $\Delta Y=3$ ($\Delta Y=8$). The results are obtained for the symmetric transverse-momentum configuration. Bands as in Fig.~\ref{Fig:C0_DY}. The harmonics are summed up to $n=30$, with a Gaussian angular resolution. The bottom subpanels display the NLL/NLO$^+$ to LL/LO ratio.}
\label{Fig:phi_sym}
\end{figure}

\begin{figure}[t]
\centering

  \includegraphics[width=0.49\textwidth]{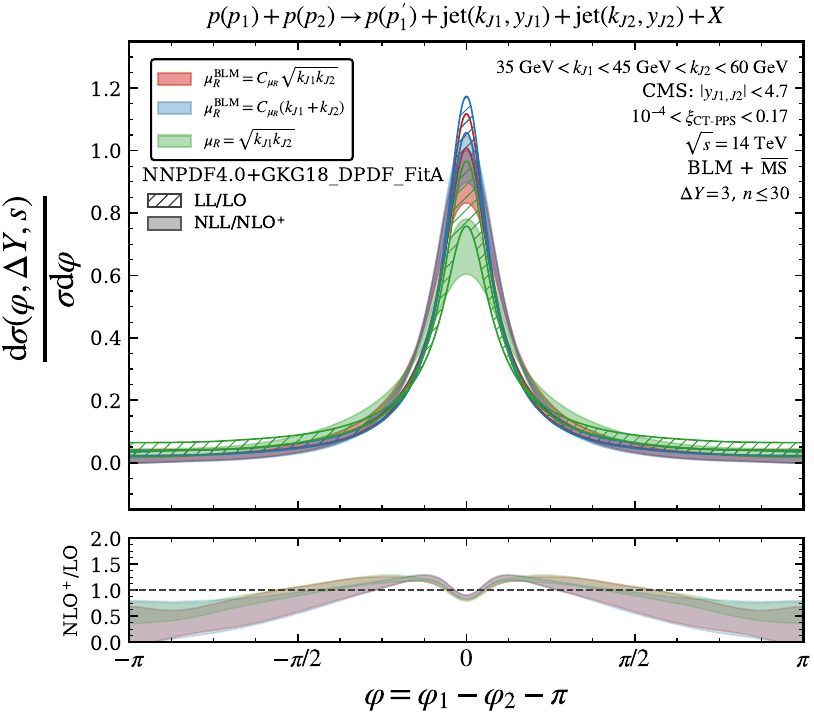}
  \includegraphics[width=0.49\textwidth]{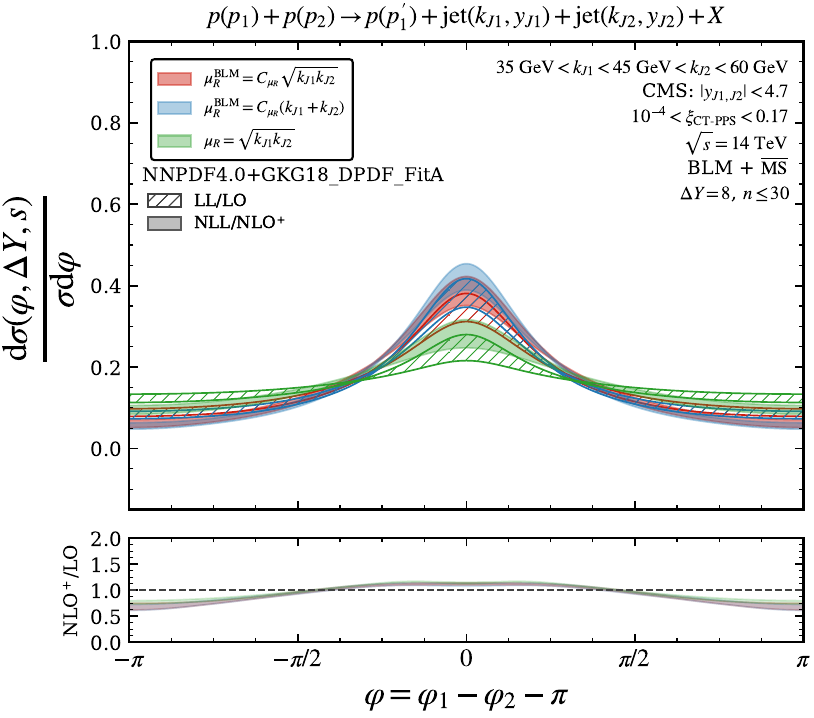}

  \vspace{0.40cm}

  \includegraphics[width=0.49\textwidth]{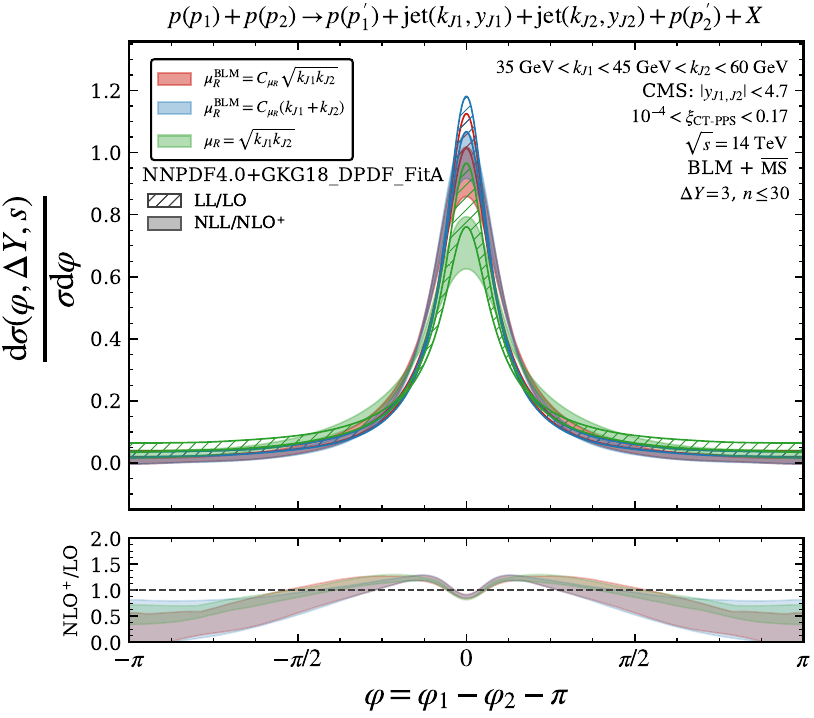}
  \includegraphics[width=0.49\textwidth]{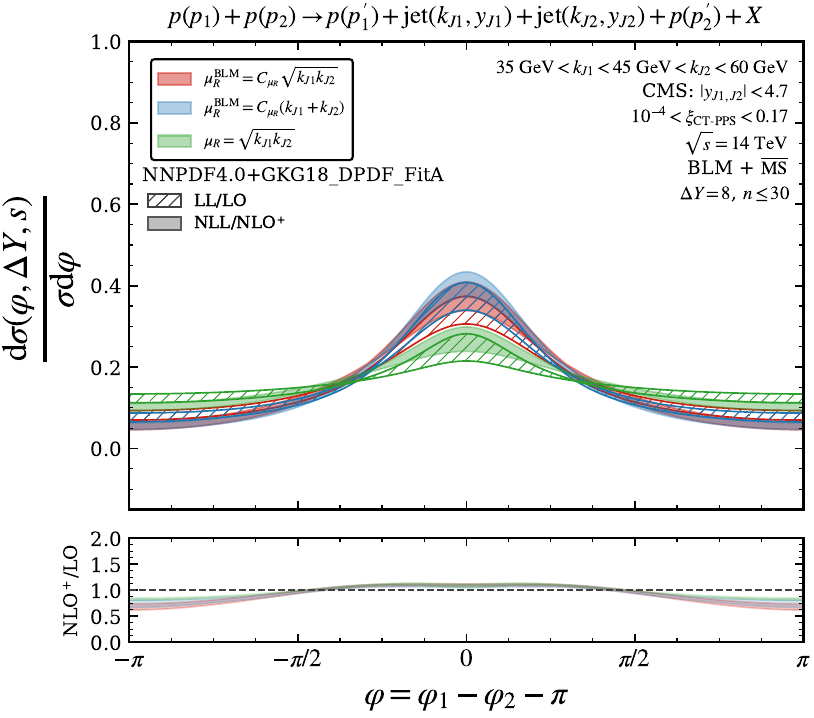}

\caption{Normalized azimuthal distribution for single-diffractive (upper panels) and double-diffractive (lower panels) Mueller--Navelet jet production at LL/LO and NLL/NLO$^+$ BFKL accuracy for $\sqrt{s}=14$~TeV. The left (right) panels correspond to a rapidity interval of $\Delta Y=3$ ($\Delta Y=8$). The results are obtained for the asymmetric transverse-momentum configuration. Bands as in Fig.~\ref{Fig:C0_DY}. The harmonics are summed up to $n=30$, with a Gaussian angular resolution. The bottom subpanels display the NLL/NLO$^+$ to LL/LO ratio.}
\label{Fig:phi_asym}
\end{figure}

%==========================
The normalized azimuthal distributions at $\Delta Y=3$ and $\Delta Y=8$ are shown in Figs.~\ref{Fig:phi_sym} and \ref{Fig:phi_asym} for the symmetric and asymmetric configurations, respectively.
The distributions are reconstructed from Eq.~(\ref{eq. 10}) using the harmonics up to $n=30$. We have checked the numerical stability of the reconstructed distributions by truncating the Fourier series at $n_{\max}=20$, $30$ and $40$. Increasing $n_{\max}$ from $30$ to $40$ changes the distributions by less than $0.1\%$ of their peak values, while truncating at $n_{\max}=20$ changes them by at most $2\%$ at $\Delta Y=3$ and by less than $0.01\%$ at $\Delta Y=8$.

All the distributions peak at $\varphi=0$, i.e. for back-to-back jets. As $\Delta Y$ increases, the peak decreases and the distribution broadens. With BLM scales at NLL/NLO$^+$ accuracy, the peak height is $\simeq1.2$--$1.7$ in the symmetric and $\simeq0.8$--$1.1$ in the asymmetric configuration at $\Delta Y=3$, and drops to $\simeq0.35$--$0.45$ (SD) and $\simeq0.25$--$0.45$ (DD) at $\Delta Y=8$. Conversely, the distribution at $\varphi=\pm\pi$, i.e. for jets emitted with the same azimuthal angle, rises from $\lesssim0.03$ at $\Delta Y=3$ to $\simeq0.05$--$0.1$ at $\Delta Y=8$. This is the decorrelation pattern predicted by Mueller and Navelet~\cite{Mueller:1986ey}: as the rapidity interval grows, more undetected gluons are emitted between the two jets, and the fraction of back-to-back events decreases. The natural-scale predictions are less peaked than the BLM ones, except for symmetric DD production at $\Delta Y=8$, where all scale choices give similar peaks; in the symmetric configuration at $\Delta Y=3$ they also have a broader uncertainty band. At $\Delta Y=3$ the LL/LO distributions are more peaked than the NLL/NLO$^+$ ones, while the latter have less weight at large $|\varphi|$. At $\Delta Y=8$ the NLL/NLO$^+$ distributions obtained with BLM scales are slightly more peaked.

{These results indicate a moderate reduction of the azimuthal decorrelation induced by higher-order corrections at large rapidity separations. 
At smaller $\Delta Y$, however, the crossing of the LL/LO and NLL/NLO$^+$ distributions shows that the peak height alone does not provide an
unambiguous measure of the overall azimuthal correlation.
}

% These features are quantified below.

\begin{figure}[t]
\centering

  \includegraphics[width=0.49\textwidth]{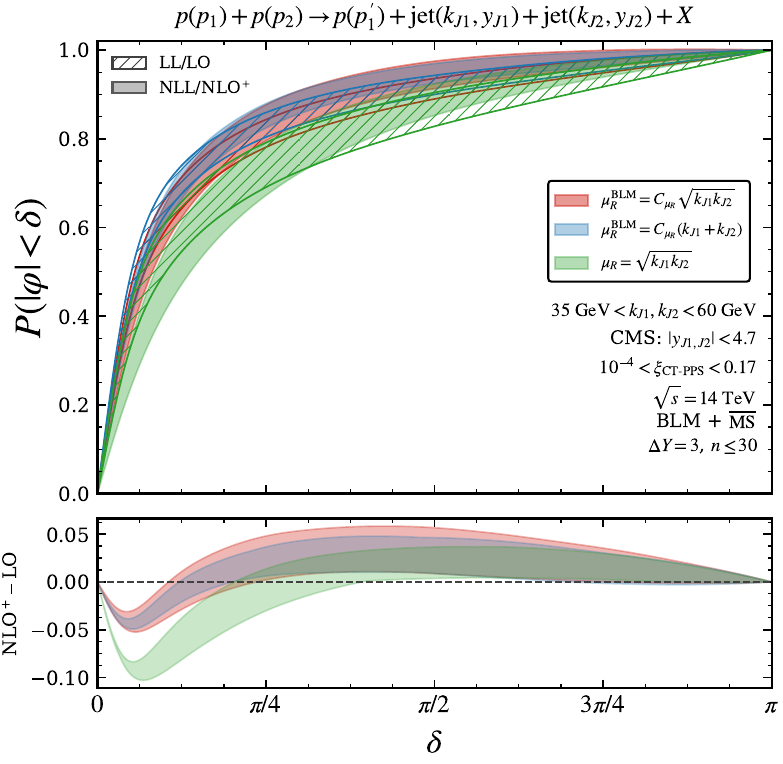}
  \includegraphics[width=0.49\textwidth]{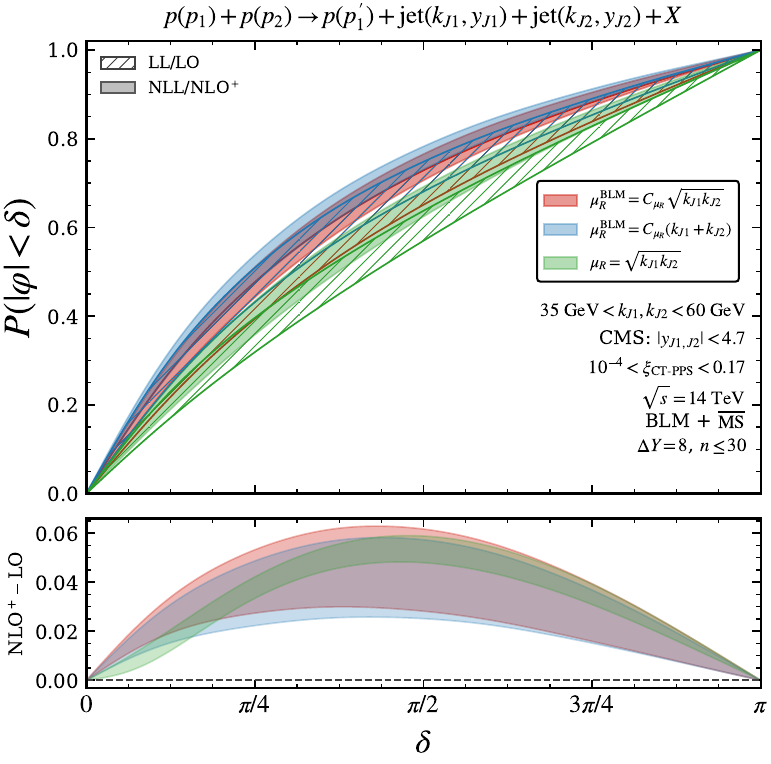}

  \vspace{0.40cm}

  \includegraphics[width=0.49\textwidth]{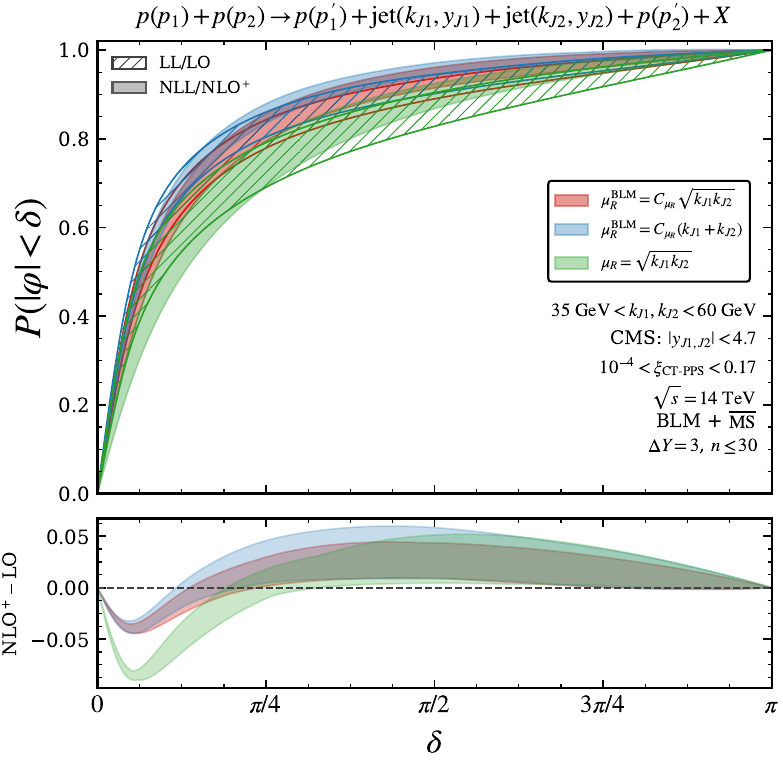}
  \includegraphics[width=0.49\textwidth]{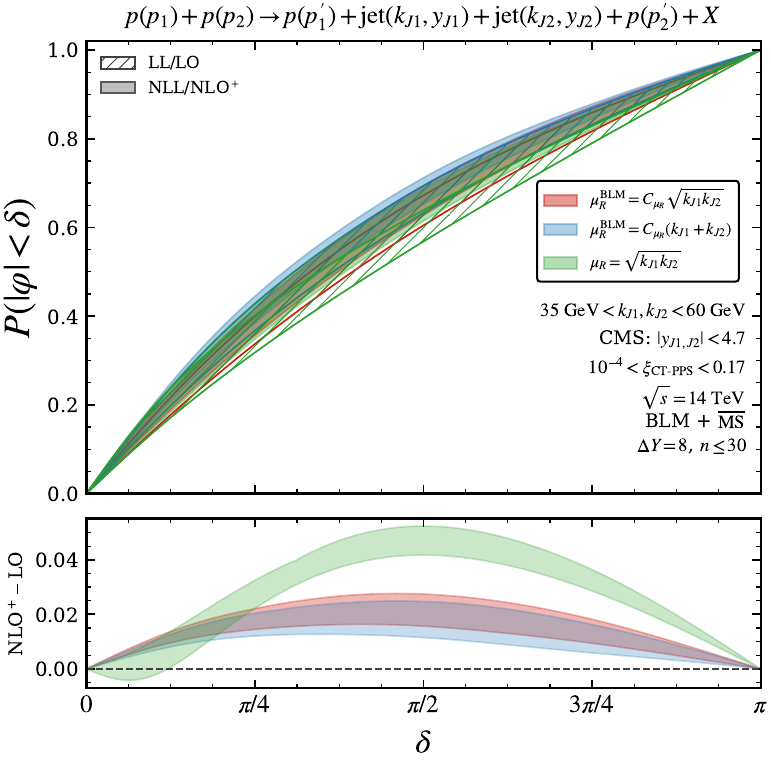}

\caption{Probability $P(|\varphi|<\delta)$, Eq.~(\ref{eq:pdelta}), for single-diffractive (upper panels) and double-diffractive (lower panels) production at LL/LO and NLL/NLO$^+$ accuracy for $\sqrt{s}=14$~TeV, in the symmetric configuration. The left (right) panels correspond to $\Delta Y=3$ ($\Delta Y=8$). Bands as in Fig.~\ref{Fig:C0_DY}; harmonics summed up to $n=30$, with a Gaussian angular resolution. The lower subpanels show the NLL/NLO$^+$ $-$ LL/LO difference.}
\label{Fig:pdelta_sym}
\end{figure}

\begin{figure}[t]
\centering

  \includegraphics[width=0.49\textwidth]{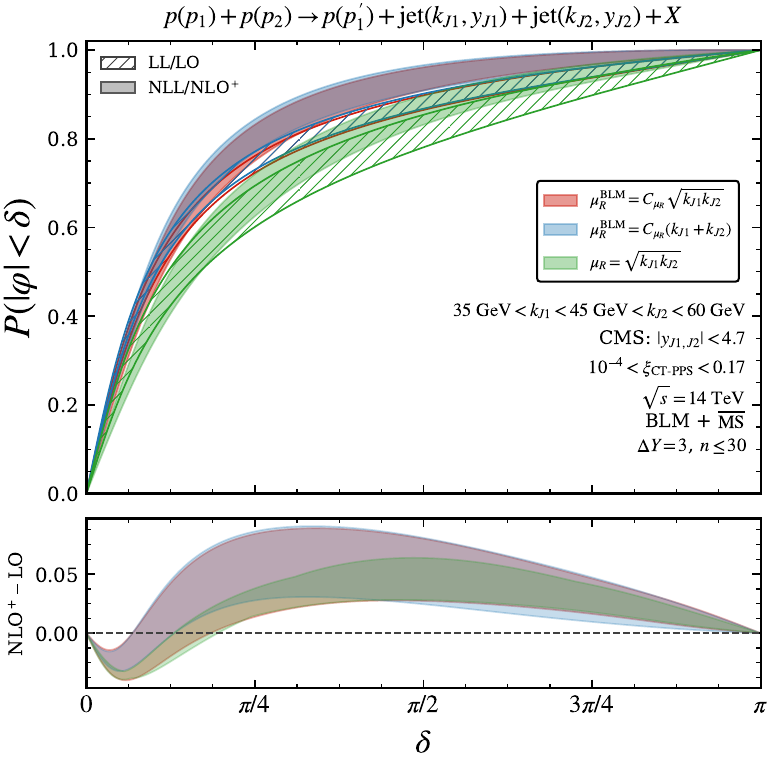}
  \includegraphics[width=0.49\textwidth]{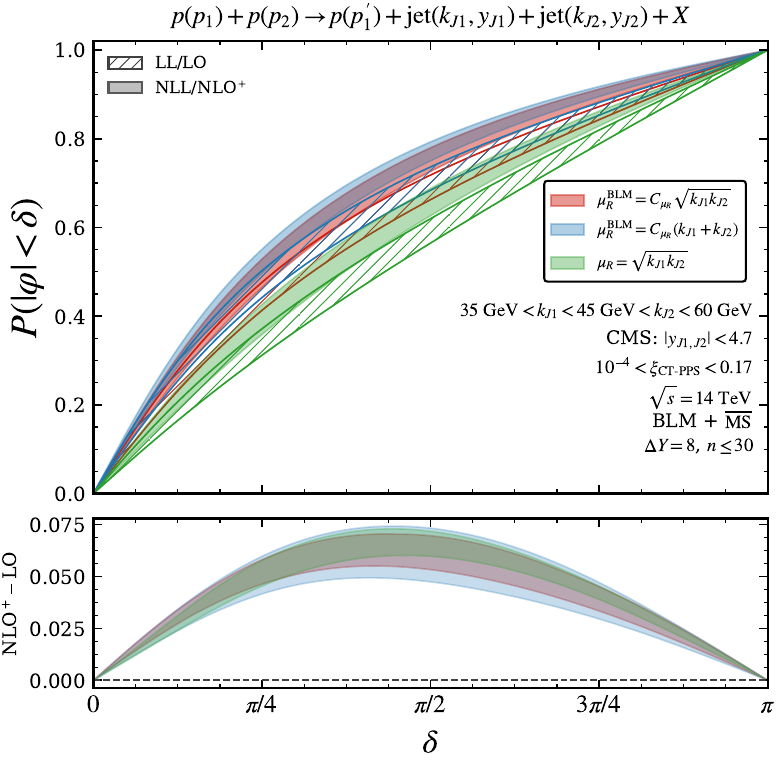}

  \vspace{0.40cm}

  \includegraphics[width=0.49\textwidth]{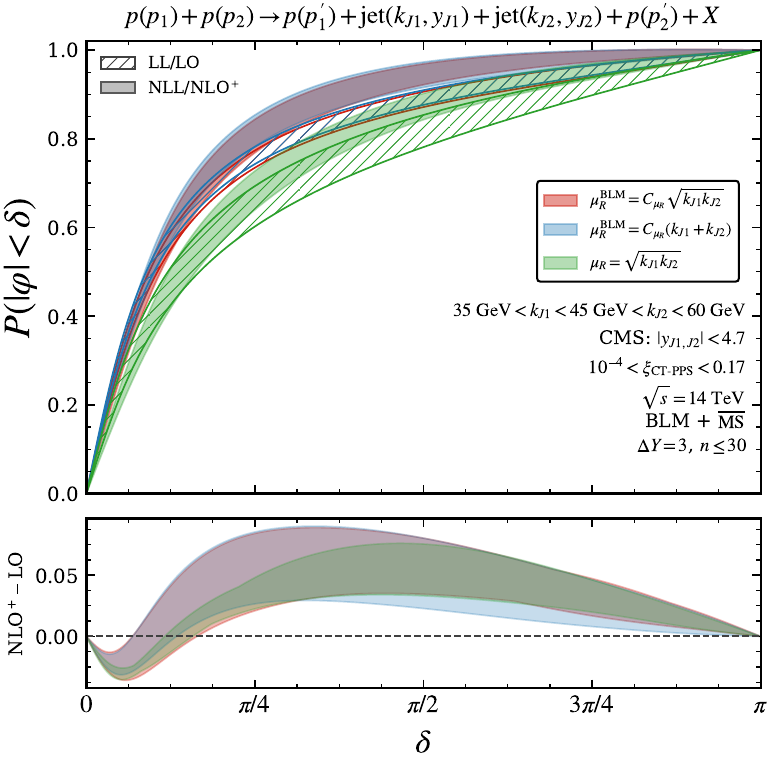}
  \includegraphics[width=0.49\textwidth]{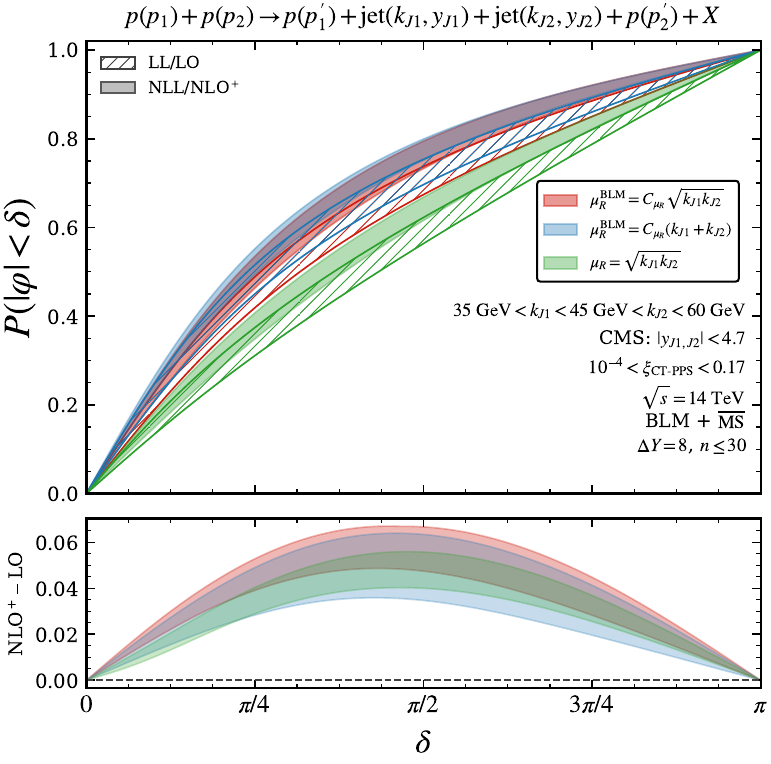}

\caption{Probability $P(|\varphi|<\delta)$, Eq.~(\ref{eq:pdelta}), for single-diffractive (upper panels) and double-diffractive (lower panels) production at LL/LO and NLL/NLO$^+$ accuracy for $\sqrt{s}=14$~TeV, in the asymmetric configuration. The left (right) panels correspond to $\Delta Y=3$ ($\Delta Y=8$). Bands as in Fig.~\ref{Fig:C0_DY}; harmonics summed up to $n=30$, with a Gaussian angular resolution. The lower subpanels show the NLL/NLO$^+$ $-$ LL/LO difference.}
\label{Fig:pdelta_asym}
\end{figure}

 To quantify the back-to-back correlation, we also consider the fraction of events in which the jets are back to back within an azimuthal window $|\varphi|<\delta$
\begin{equation}
 P(|\varphi|<\delta)=\int_{-\delta}^{\delta}\text{d}\varphi\,\frac{1}{\sigma}\frac{\text{d}\sigma}{\text{d}\varphi}
 =\frac{\delta}{\pi}+\frac{2}{\pi}\sum_{n=1}^{\infty}\langle\cos(n\varphi)\rangle\,\frac{\sin(n\delta)}{n}\,,
 \qquad 0\le\delta\le\pi\,.
 \label{eq:pdelta}
\end{equation}
The probability rises from $P=0$ at $\delta=0$ to $P=1$ at $\delta=\pi$, and an uncorrelated pair gives $P=\delta/\pi$. Figures~\ref{Fig:pdelta_sym} and \ref{Fig:pdelta_asym} show $P(|\varphi|<\delta)$ at $\Delta Y=3$ and $\Delta Y=8$. The lower panels display the difference between the NLL/NLO$^+$ and LL/LO results, taken at the same scale before forming the band. A higher curve corresponds to a stronger back-to-back correlation, and a positive NLL/NLO$^+$ $-$ LL/LO difference at a given $\delta$ means that the NLL/NLO$^+$ prediction places more events inside that window. Since $\text{d}P(|\varphi|<\delta)/\text{d}\delta=2\,(1/\sigma)\,\text{d}\sigma/\text{d}\varphi|_{\varphi=\delta}$, integrating $\langle\cos\varphi\rangle=\int_0^\pi\text{d}\delta\,\cos\delta\;\text{d}P(|\varphi|<\delta)/\text{d}\delta$ by parts gives
\begin{equation}
 \langle\cos\varphi\rangle=-1+\int_0^\pi\text{d}\delta\,\sin\delta\;P(|\varphi|<\delta)\,,
 \label{eq:cos_pdelta}
\end{equation}
i.e. $\langle\cos\varphi\rangle$ is the area under $P(|\varphi|<\delta)$ weighted by $\sin\delta$. The weight is largest at $\delta=\pi/2$ and vanishes for small windows.
{Consequently, a reduction of the peak height at $\varphi=0$ does not necessarily imply a weaker overall azimuthal correlation. 
The latter depends on the redistribution of probability over the full angular range, as quantified by the integrated observable.
}

Our results for  $\Delta Y=8$, with BLM scales, show that the difference is positive {for the central predictions
over the nontrivial angular-window range
$0<\delta<\pi$}, with a maximum of
$0.02$--$0.07$ at
$\delta\simeq0.4\pi$--$0.5\pi$.
{This behavior indicates that the NLL/NLO$^+$ predictions favor a stronger overall back-to-back correlation compared to LL/LO. 
In particular, the enhancement extends over a broad range of angular windows, rather than being restricted to the first azimuthal moment.
}
%For any window size the NLL/NLO$^+$ prediction thus contains more back-to-back events, i.e. it is more strongly correlated.
With the natural scale in the symmetric configuration, the difference is compatible with zero for small windows. All curves also move towards the uncorrelated limit $\delta/\pi$, most visibly for symmetric DD production.

At $\Delta Y=3$ the difference changes sign as a function of the window size. It is negative for $\delta\lesssim0.2$--$0.6$, or up to $\delta\simeq0.8$--$1$ with the natural scale in the symmetric configuration, since the LL/LO distribution is more narrowly peaked around $\varphi=0$. For larger windows it is positive, reaching $0.02$--$0.07$, i.e. the NLL/NLO$^+$ prediction contains fewer events far from the back-to-back configuration. Since the weight in Eq.~(\ref{eq:cos_pdelta}) suppresses small windows, the region where the difference is positive dominates, and the NLL/NLO$^+$ prediction has the larger $\langle\cos\varphi\rangle$ even though its peak is lower. 

{
A single number summarizing this behavior is the
hemispheric back-to-back probability,
$P_{\mathrm{hem}}\equiv P(|\varphi|<\pi/2)$,
which measures the fraction of events in which
the two tagged jets are emitted into opposite
azimuthal hemispheres.
For this particular choice of the angular window,
Eq.~(\ref{eq:pdelta}) reduces to
}
\begin{equation}
{
P_{\mathrm{hem}}
=
\frac{1}{2}
+
\frac{2}{\pi}
\sum_{m=0}^{\infty}
\frac{(-1)^m}{2m+1}
\langle\cos[(2m+1)\varphi]\rangle
}\,.
\label{eq:phem}
\end{equation}
{
Only odd azimuthal harmonics contribute, with higher-order terms progressively suppressed by their Fourier weights.
For completely uncorrelated jets, $P_{\mathrm{hem}}=1/2$, while larger values indicate a preference for back-to-back emission.
This observable therefore provides a compact
and experimentally intuitive measure of the overall azimuthal correlation.
Our predictions show that $P_{\mathrm{hem}}$ is enhanced at NLL/NLO$^+$ relative to LL/LO by approximately $0.02$--$0.07$ in all configurations, at both $\Delta Y=3$ and $\Delta Y=8$.
The same qualitative pattern is observed for both SD and DD production. It is important to emphasize that the DD predictions at $\Delta Y=8$, particularly in the asymmetric configuration, should be interpreted with some caution, since they probe the region close to the kinematic boundary imposed by the proton momentum-loss acceptance.} {Although the same qualitative trend emerges in the central predictions, the overlap of the perturbative uncertainty bands limits our ability to quantitatively distinguish the NLL/NLO$^+$ enhancement from the LL/LO prediction.}


 A final comment is in order. In our analysis, we have assumed a constant proton acceptance, $10^{-4}<\xi<0.17$.
The actual acceptance of the forward proton spectrometers depends on the LHC optics and run conditions~\cite{CMS:2022hly}. 
Through the bound $x_J\le\xi_{\max}$, the value of $\xi_{\max}$ controls both the normalization and the reach in $\Delta Y$.
The SD cross sections, of order $10^2$--$10^3$~pb at moderate $\Delta Y$, indicate that this channel can be studied over a sizable range of rapidity separations, whereas the DD channel is limited to smaller $\Delta Y$ by its much lower rate. 
A realistic estimate of event rates, including pile-up effects on proton tagging, is beyond the scope of this work.

\clearpage
%==========================
\section{Summary}
\label{sec:summary}
%==========================

{We have investigated single- and double-proton diffractive Mueller--Navelet jet production at $\sqrt{s}=14~\mathrm{TeV}$ within hybrid collinear and high-energy factorization, combining a resolved-Pomeron description of the diffractive proton inputs with NLL BFKL resummation and NLO jet impact factors.
We have used the NLL/NLO$^+$ representation, where the exponentiated NLL Green's function is combined with the unexpanded product of the two NLO jet impact factors, retaining selected beyond-NLO terms generated by the product of their NLO corrections.
Within this framework, we have compared natural and BLM-optimized scales for symmetric and disjoint jet transverse-momentum windows.}

{We have shown that the azimuthally averaged spectra receive sizeable higher-order corrections and are strongly shaped by the available longitudinal phase space, especially when both protons remain intact. The normalized moments decrease as the jet rapidity separation grows, whereas ratios of higher harmonics are less sensitive to higher-order effects and scale choices, particularly with BLM optimization. Disjoint transverse-momentum windows lead to more regular optimized scales and appear to be a promising choice for correlation studies. Integrated fractions of events in back-to-back angular windows complement the moments by quantifying the event redistribution induced by higher-order corrections. Perturbative stability, however, remains observable- and selection-dependent. We predict similar SD and DD decorrelation patterns across much of the explored range, motivating future comparisons of angular observables for different proton-tagging selections.}

The present study complements the expanding LHC program on diffractive processes, which has recently reported the production of energetic jets and electroweak bosons in events with a tagged forward proton at $13.6~\mathrm{TeV}$ \cite{CMS:2026dwb}. Extending these measurements to large jet rapidity intervals and azimuthal correlations—such as those probed by diffractive Mueller--Navelet observables—adds sensitivity to resummed radiation between widely separated jets and can further sharpen our understanding of QCD at high energies.

Finally, our results encourage benchmarking these resummed predictions against fixed-order and parton-shower calculations. Refining the angular reconstruction will allow us to discriminate between competing descriptions of QCD radiation. Future work will extend this analysis to include realistic experimental cuts and fiducial proton and jet selection criteria.

%\textcolor{red}{This perspective connects with the expanding experimental program of proton-tagged hard scattering. The recent preliminary CMS observation of energetic jets and electroweak bosons associated with a tagged forward proton at $13.6~\mathrm{TeV}$~\cite{CMS:2026dwb}, including differential signal fractions and longitudinal asymmetries, motivates extending these studies to jet rapidity intervals and azimuthal correlations. In parallel, improved DPDF extractions~\cite{Salajegheh:2023DPDF} and NLO calculations matched to parton showers for diffractive DIS and photoproduction~\cite{Krauss:2024Diffraction} provide complementary ingredients for a broader precision program. Diffractive Mueller--Navelet observables add sensitivity to resummed radiation between widely separated jets to this program.}

\section*{Acknowledgements}
V.P.G. would like to thank the
members of the  Departamento de Física y Matemáticas, Universidad de Alcal\'a (UAH), Spain, for their warm hospitality
during the initial phase of this study. Moreover, V.P.G. acknowledges highly valuable discussions with Marek Tasevsky regarding diffraction at the LHC over the past decade. J.V.B. and V.P.G. were partially supported by CNPq,  FAPERGS and INCT-FNA (Process No. 408419/2024-5).
F.G.C. and J.V.B. were supported by the Atracción de Talento Grant No. 2022-T1/TIC-24176 from the Comunidad Autónoma de Madrid, Spain.

\bibliographystyle{apsrev4-1} %apsrev4-2 gives an error when "journal" entry is missing in a reference
\bibliography{bibliography}

\end{document}